\documentclass[prd,twocolumn,floatfix,superscriptaddress,nofootinbib]{revtex4-1}
\usepackage{dcolumn,amsmath}
\usepackage{graphicx}
\usepackage{braket}
\usepackage{bm}
\usepackage{amssymb}
\usepackage{hyperref}
\usepackage{multirow}
\usepackage{footnote}
\usepackage{subcaption}
\usepackage{ragged2e}
\usepackage{xcolor}
\usepackage{pdfcomment}
\usepackage[justification=justified,labelfont=bf,singlelinecheck=off]{caption}
\usepackage{threeparttable,booktabs}  
\usepackage{subcaption,siunitx,booktabs}
\usepackage{caption,afterpage,tabularx}
\usepackage{diagbox}
\usepackage{mathrsfs}
\usepackage{physics}
\usepackage{cancel}
\usepackage{amsmath}
\usepackage{amssymb}
\usepackage{color}
\usepackage{CJKutf8}

\newcommand{\JSU}{
School of Physics and Electronic Engineering,
\\Jiangsu University, Zhenjiang, 212013 Jiangsu, China\\
}

\newcommand{\MUST}{State Key Laboratory of Lunar and Planetary Sciences,
\\Macau University of Science and Technology, 999078 Macao, China}

\newcommand{\NJU}{Institute of Science and Technology for Deep Space Exploration, Nanjing University, Suzhou Campus, Suzhou, 215163 Jiangsu, China}

\begin{document}

\title{
Multi-Harmonic Josephson Dynamics from Symmetry-Invariant Conversion Channels with an Application to CP-Sensitive Cooper-Pair Conversion
}
\author{Yongliang Hao}
\affiliation{\JSU}

\author{Liangkai Wu}
\affiliation{\JSU}

\author{Yuanping Chen}
\affiliation{\JSU}

\author{Dongdong Ni}
\email{ddni@nju.edu.cn}
\affiliation{\NJU}
\affiliation{\MUST}

\date{\today}

\begin{abstract}

Coherent conversion in multicomponent condensates can proceed through several symmetry-allowed channels, giving rise to dynamics beyond the conventional single-harmonic Josephson description. We develop a basis-invariant phenomenological framework in which coherent conversion channels are constructed from symmetry-invariant tensor contractions and classified by integer phase-winding numbers. When evaluated in a coherent condensate background, these channels generate distinct Josephson harmonics whose projected amplitudes contribute coherently to the off-diagonal mixing of an effective two-level Hamiltonian. We illustrate the formalism with two channels of winding numbers $q_1=1$ and $q_2=2$ in a collective neutron--antineutron Cooper-pair system. The reduced basis consists of dressed condensate branches dominated by neutron ${}^{1}S_0$ and antineutron ${}^{3}P_2$ pairing, rather than fixed-baryon-number two-particle states. In this application, the two harmonics are associated with single- and double-pair conversion contributions carrying $\Delta B_1=-4$ and $\Delta B_2=-8$, respectively. Their interference modifies the collective transition probability, oscillation timescale, current-phase relation, and CP-sensitive differences between ordinary and CP-conjugate responses. This work provides a general effective decription for multi-harmonic coherent conversion, collective-state mixing, and charge-transfer dynamics in systems with multiple symmetry-allowed conversion channels.

\end{abstract}

\maketitle

\section{Introduction}

The Josephson effect is a basic manifestation of quantum coherent tunneling~\cite{Josephson1962}. In a weakly coupled condensate system, quantum coherent tunneling produces a dissipationless current that depends on the relative phase between the condensates~\cite{Josephson1962}. The Josephson effect provides experimental access to the relative phase between weakly coupled condensates, allowing such a phase difference to be treated as a dynamical variable \cite{Josephson1962,anderson1963probable}. Its phase-sensitive response has important applications in superconducting electronics, quantum metrology, and quantum information science~\cite{Anderson1966,Barone1982,Tinkham2004}. The underlying principle is much more general than the conventional superconducting junctions. The Josephson-type coherent effects also occur in other macroscopically coherent systems, including superfluid helium \cite{sukhatme2001observation,Hoskinson2006}, ultracold Bose-Einstein condensates \cite{Albiez2005,Levy2007}, exciton-polariton systems \cite{Lagoudakis2010,Abbarchi2013}, magnon condensates \cite{Kreil2021,Autti2021}, fermionic superfluids~\cite{Valtolina2015,Pascucci2020}
These examples illustrate that the Josephson effect is a generic property of many coherently coupled condensates, and is not restricted to a specific microscopic realization.

An important generalization arises when several interacting order parameters or internal degrees of freedom are present~\cite{Cuozzo2024,Zhang2025}. Typical examples of such systems are multiband superconductors \cite{Silaev2012,Stanev2010}, spinor condensates \cite{Ho1998,StamperKurn2013}, tensor condensates \cite{yasui2019reexamining,Kobayashi2021}, and more general multifield systems where the order parameters satisfy nontrivial internal symmetries~\cite{Calabrese2003,Codello2020}.  In such systems, coherent conversion is not necessarily controlled by a single tunneling amplitude or phase difference. Several symmetry-allowed channels can participate at the same time, resulting in phase locking, interference, frustration, and higher harmonics in the current-phase relations~\cite{Leggett1966,ng2009broken,LinHu2012,guarcello2022frustration}. More generally, when several coherent amplitudes have different CP-odd and CP-even phase dependencies, their interference can produce observables that distinguish a process from its CP-conjugate counterpart \cite{branco1999violation,PDG2026}. In this manner, such a construction extends the familiar interference mechanism of direct CP violation, in which observables depend on relative CP-odd and CP-even phases \cite{branco1999violation,PDG2026}.

Existing multicomponent Josephson models already incorporate multiple intercomponent Josephson couplings, competing coherent tunneling channels, frustrated phase locking, and higher-harmonic phase dynamics \cite{ng2009broken,guarcello2022frustration}.
However, a specific challenge emerges if the involved order parameter transforms non-trivially under an internal or spacetime symmetry group. In such a case, the components and the phases of the field would typically be basis-dependent, while physical observables could be defined through basis-invariant combinations \cite{davidson2005basis,ivanov2019beyond}.  
Therefore, the coherent channels can be described through basis-independent quantities rather than individual field phases. Such a description is important especially when there are many channels that are allowed by symmetries but have different winding numbers~\cite{goldobin2007josephson}.

To realize this basis-independent description, we develop our framework in terms of symmetry-invariant conversion operators. The conversion channels are constructed from symmetry-invariant conversion operators and thus do not depend on particular field components or phase conventions. When evaluated in a coherent condensate background, each invariant channel acquires an amplitude and an integer phase-winding number, and the winding number determines the Josephson harmonic generated by that channel. The coherent interferences among these channels can generate higher-harmonic Josephson dynamics, phase locking, frustration, and CP-sensitive effects.

As a phenomenological application, we consider coherent pair-conversions between two reduced condensate branches dominated by neutron ${}^{1}S_0$ and antineutron ${}^{3}P_2$ pairings.  
As discussed in Ref.~\cite{mohapatra2021affleck}, the pair-conversion process $nn\rightarrow\bar n\bar n$ can arise in the Affleck--Dine framework~\cite{affleck1985new,dine1995supersymmetry,dine1996baryogenesis} or in related variants~\cite{babichev2019affleck,lloyd2021minimal}, although the corresponding transition probability may be extremely small~\cite{mohapatra2021affleck}.
The application is also motivated by single-neutron conversion $n$-$\bar n$~\cite{phillips2016neutron} and by the expected occurrence of neutron ${}^{1}S_0$ and ${}^{3}P_2$ pairing in neutron-star matter \cite{page2013pairing,yasui2020coexistence}.
This application can serve as a useful demonstration of the invariant-channel construction rather than as a first-principles quantitative model of a particular neutron-star environment.

This paper is organized as follows. In Section~\ref{sec:Invariant-channel}, the basis-invariant formalism and the general effective Lagrangian is introduced. In Section~\ref{sec:formalism}, the simplified two-level Hamiltonian is constructed, and the CP-sensitive observables are defined. Then it is applied to the neutron-antineutron Cooper-pair scenario. Finally, we present the numerical results in Section~\ref{sec:results-discussion}, and summarize the main conclusions and limitations in Section~\ref{sec:conclusion}.

\section{Invariant-channel formalism}
\label{sec:Invariant-channel}

\subsection{Basis invariance and physical symmetry}
\label{subsec:IIA}

Invariant tensor contractions and polynomial invariants associated with continuous symmetry groups have long been explored in classical invariant theory, representation theory, and orbit geometry~\cite{Weyl1946,Olver1999,Goodman2000,Procesi2007,DerksenKemper2002}. Recent studies of tensor invariants and machine-learning-assisted invariant discovery also use invariant rings, tensor contractions, and orbit-space classifications~\cite{Cvitanovic2008,elamaran2026machine}. In this work, we use these mathematical structures to formulate symmetry-invariant coherent conversion channels in multicomponent condensates with non-Abelian internal structure. We then focus on their implications for multi-harmonic Josephson dynamics and CP-sensitive observables.

Many physical systems have symmetry groups with a general form
\begin{equation}
G \equiv U(1)_{g}\times G_{1}\times G_{2}\times G_{3}\times\cdots,
\end{equation}
where $U(1)_{g}$ denotes a global or gauge phase symmetry, and $G_i$ can be Abelian or non-Abelian groups such as $U(1)$, $SU(N)$, and $SO(N)$. The groups $G_i$ may describe spin, orbital, flavor, color, pseudospin, or other internal transformations. The typical examples of this include the Standard Model gauge group $U(1)_Y\times SU(2)_L\times SU(3)_c$~\cite{Glashow1961,Weinberg1967,Salam1968}, superfluid $^3$He with symmetry $U(1)_N\times SO(3)_S\times SO(3)_L$~\cite{Leggett1975,VollhardtWoelfle1990,bruder1986symmetry}, spinor Bose-Einstein condensates with $U(1)\times SO(3)$~\cite{Ho1998,Ohmi1998,Kawaguchi2012,Ueda2014}, and dense-QCD color-superconducting phases involving $U(1)_B\times SU(2)_L\times SU(2)_R\times SU(3)_c$~\cite{Alford2008,Fujimoto2020}. In such systems, observables may depend not only on Abelian phase coherence but also on non-Abelian tensor structure, relative internal orientation, symmetry locking, and interference among symmetry-allowed conversion channels. When the interacting fields belong to different tensor representations, an additional field or spurion may be required to form a symmetry-invariant contraction. The field $X$ introduced below plays such a role and may also carry the explicit transformation structure of the global quantum numbers.

Inspired by these structures, we develop a non-Abelian invariant-channel description of coherent conversion for an arbitrary product symmetry group $G$.
Extending the idea that physical information must be encoded in basis-independent quantities~\cite{davidson2005basis}, we assign symmetry-invariant tensor contractions to distinct physically meaningful coherent conversion channels, thus providing a generalization of the field theoretic treatment of the non-Abelian Josephson effect~\cite{Esposito2007}. Following the requirement that physical information should be expressed through basis-independent quantities~\cite{davidson2005basis}, we connect distinct coherent conversion channels by symmetry-invariant tensor contractions. This extends the field-theoretic treatment of the non-Abelian Josephson effect~\cite{Esposito2007} to the present multi-channel scenario.

The framework applies the conventional ideas of rephasing and spurion invariance~\cite{Greenberg1985,DAmbrosio2002} to multifield, multi-harmonic systems, including processes that change global quantum numbers such as baryon ($B$) or lepton  ($L$) number. The invariant channels determine the phase windings, Josephson harmonics, channel interference, and CP-sensitive observables.

Consider a collection of complex tensor fields
\begin{equation}
\mathcal A
=
\left\{
A^{(1)},A^{(2)},\ldots,A^{(i)},\ldots,A^{(N)}
\right\},
\end{equation}
with $A^{(i)}\in V_i$. The corresponding representation spaces form the total field-configuration space
\begin{equation}
\mathcal{V}
=
\bigoplus_{i=1}^{N}V_i.
\end{equation}

Each $A^{(i)}$ may be a complex scalar, vector, matrix, or higher-rank tensor and transforms under $g\in G$ as
\begin{equation}
A^{(i)}
\longrightarrow
T_i(g)A^{(i)} .
\end{equation}
Configurations connected by the transformation of $G$ belong to the same symmetry orbit.  The corresponding orbit space is \cite{Olver1999,Goodman2000}
\begin{equation}
\mathcal M_{\rm orb}=\mathcal{V}/G .
\label{eq:orbit-space}
\end{equation}

In this context, symmetry invariance and independence of field-basis conventions have distinct meanings. A field-basis redefinition changes the components of the fields and the corresponding coupling tensors without affecting physical predictions. By contrast, a physical global transformation can relate distinct condensate configurations, particularly when the symmetry is spontaneously broken \cite{brauner2010spontaneous}. Accordingly, we use the orbit space $V/G$ only to classify symmetry orbits and their invariant functions, rather than identifying it with the full physical configuration space. Physically relevant relative phases and internal orientations associated with spontaneously broken global symmetries are retained, while genuine gauge redundancies are removed. All background fields and spurions are included when constructing the corresponding invariant combinations.

Symmetry-invariant tensor contractions and polynomial invariants that belong to the invariant ring \cite{Weyl1946,Procesi2007} are used to construct quantities that characterize the system. The effective operators considered below may contain both fields and their Hermitian conjugates. Accordingly, the relevant invariant contractions are elements of the invariant algebra
\begin{equation}
\mathbb C[\mathcal V\oplus\mathcal V^{*}]^{G}.
\end{equation}
A set of invariant contractions may be written as
\begin{equation}
\mathcal I_a(\mathcal A)
\in
\mathbb C[\mathcal V\oplus\mathcal V^{*}]^{G},
\end{equation}
with
\begin{equation}
\mathcal I_a(g\cdot\mathcal A)
=
\mathcal I_a(\mathcal A),
\qquad
g\in G .
\end{equation} 
A sufficiently complete set of invariants could distinguish generic symmetry orbits through their invariant coordinates \cite{Olver1999,Procesi2007,DerksenKemper2002}. Physical quantities can then be expressed through orbit-invariant combinations rather than basis-dependent field components, gauge conventions, or specific representations of internal tensor orientations.

In the Abelian limit this construction is the well-known rephasing-invariant framework widely used in the study of CP violation~\cite{haber2012group, branco2016group}. The non-Abelian formulation generalizes the same logic to fields transforming under nontrivial tensor representations, where the invariant structures may contain both phase information and nontrivial contractions of internal indices.

The invariant description is also useful to characterize CP symmetry. Let $\mathcal A\in\mathcal V$ be a field configuration and let CP act as \cite{ecker1981quark,ecker1984spontaneous,ecker1987standard,neufeld1988generalized,ivanov2019beyond}
\begin{equation}
\mathcal A
\longrightarrow
\mathcal A^{\rm CP}
=
\Gamma\mathcal A^{*},
\end{equation}
where $\Gamma$ denotes the transformation matrix of the internal indices. A configuration is CP equivalent to the original one only if both lie on the same symmetry orbit. Equivalently, there should exist $g\in G$ such that
\begin{equation}
\Gamma\mathcal A^{*}
=
g\cdot\mathcal A .
\end{equation}
This condition is equivalent to the following expression for a complete set of orbit-separating invariants:
\begin{equation}
\mathcal I_a(\mathcal A)
=
\mathcal I_a(\Gamma\mathcal A^{*})
\qquad
\forall a .
\end{equation}
If any orbit-separating invariant differs, the two configurations occupy different invariant-coordinate points. The difference between these invariant coordinates thus provides a basis-independent diagnostic of CP-sensitive structure. In a dynamical conversion problem, the observable CP response is further determined by the transformation properties of the effective couplings and channel phases entering the interaction.

For coherent conversion, the invariant operators are evaluated in the condensate background. For the class of multi-harmonic systems considered here, the channels are organized by a common collective conversion phase $\Theta$ and integer phase-winding numbers $q_a$, namely $\mathcal I_a=|\mathcal I_a|e^{iq_a\Theta}$. Here, $\Theta$ denotes a physical relative phase between the coupled condensate sectors, rather than a removable field-basis phase.

In this work, $q_a$ is a phase winding number and should not be identified with a specific microscopic charge transfer at the level of the general formalism. Relating $q_a$ to a microscopic charge transfer requires additional information about the collective phase and the relevant symmetry charge. The application-specific relation between the winding number and baryon-number transfer is introduced in Sec.~\ref{subsec:GL}.

Under a general CP transformation, the collective conversion phase and
an invariant channel with winding number $q_a$ transform as
\begin{equation}
\mathcal I_a\longrightarrow
e^{iq_a\zeta}\mathcal I_a^\dagger,
\qquad
\Theta\longrightarrow\zeta-\Theta.
\label{eq:CP-channel-transform}
\end{equation}
Here $\zeta$ denotes the phase appearing in the definition of the CP-conjugate basis. A change of phase convention requires a consistent transformation of $\zeta$ and the other phase parameters, so that physical observables remain unchanged. Throughout the numerical analysis, we thus adopt a fixed phase-alignment rule, $\zeta_I=-2\gamma_1$, when comparing the ordinary process with its CP-conjugate process.

If the $a$-th interaction channel has a complex coupling and response function,
\begin{equation}
g_a e^{i\delta_a}F_a(\omega),
\qquad
F_a(\omega)=|F_a(\omega)|e^{i\gamma_a},
\end{equation}
then the corresponding harmonic phase can be written as
\begin{equation}
\Phi_a
=
q_a\Theta+\delta_a+\gamma_a.
\end{equation}
Here $\delta_a$ is the CP-odd phase and $\gamma_a$ is the CP-even channel phase \cite{branco1999violation, PDG2026}. Since an overall rephasing of $\Theta$ is convention dependent, physical phase dependence must be expressed in terms of combinations which are invariant under consistent rephasings of both the couplings and the condensate state. For two channels $a$ and $b$, a useful rephasing-invariant phase can be written as
\begin{equation}
\Phi^{\rm inv}_{ab}
=
q_b(\delta_a+\gamma_a)
-
q_a(\delta_b+\gamma_b).
\end{equation}
For the two-harmonic realization used below, $q_1=1$ and $q_2=2$, this becomes
\begin{equation}
\Phi_{\rm inv}
=
2(\delta_1+\gamma_1)
-
(\delta_2+\gamma_2).
\end{equation}
Thus the CP-sensitive interference depends on the invariant relative phase rather than on any individual phase parameter.

To interpret the CP sensitivity, it is useful to decompose this combination of phases into CP-odd and CP-even parts, i.e. $\Delta_{\rm odd}\equiv 2\delta_1-\delta_2$ and $\Delta_{\rm even}\equiv 2\gamma_1-\gamma_2$, such that $\Phi_{\rm inv}=\Delta_{\rm odd}+\Delta_{\rm even}$. Here, $\Delta_{\rm odd}$ is CP-odd and $\Delta_{\rm even}$ is CP-even.  Hence $\Phi_{\rm inv}$ is a useful relative-phase invariant, but should not in general be taken as a purely CP-odd invariant.

Thus the non-Abelian extension has two key ingredients. On the one hand, the invariant tensor contractions specify the coherent channels. On the other hand, their winding numbers specify the associated Josephson harmonics. Different channels can then interfere without attributing any physical meaning to field components that are basis dependent or to isolated phase conventions. These invariant channels are used in the following to construct the effective interaction and its reduced dynamical description.

\subsection{General Effective Lagrangian}

We next construct the effective Lagrangian from the symmetry-invariant conversion channels introduced above. Consider a coherent transition between two sectors described by the complex fields $A^{(J_i)}$ and $B^{(J_f)}$, which are associated schematically with the spectroscopic states (see e.g. Refs. \cite{fujita1972ginzburg,yasui2019reexamining}) 
\begin{equation}
A^{(J_i)}\sim{}^{2S_i+1}L_{i,J_i},
\qquad
B^{(J_f)}\sim{}^{2S_f+1}L_{f,J_f}.
\end{equation}
Here, $S_i$ and $S_f$ are the total spins of the paired states, $L_i$ and $L_f$ their relative orbital angular momenta, and $J_i$ and $J_f$ the total angular momenta. The superscripts $J_i$ and $J_f$ specify the angular-momentum irreducible representations of the two fields. Since no particular microscopic realization is assumed at this stage, $A$ and $B$ could be elementary fields, composite operators, collective degrees of freedom or low energy order parameters. 
The construction is based on their transformation properties under the relevant spacetime and internal symmetries.

If $A^{(J_i)}$ and $B^{(J_f)}$ transform in different representations, a field or spurion $X^{(J_s)}$ may be required to form a symmetry-invariant conversion operator. The lowest order invariant is given by
\begin{equation}
\begin{split}
\mathcal{I}_{a}
=&
\left[
B^{(J_f)\dagger}
\otimes
A^{(J_i)}
\otimes
X^{(J_s)}
\right]_{J=0}^{(a)}
\\
=&
\sum_{m_f,m_i,m_s}
C^{(a)}_{J_fm_f,\,J_im_i,\,J_sm_s}
B^{(J_f)\dagger}_{m_f}
A^{(J_i)}_{m_i}
X^{(J_s)}_{m_s}.
\end{split}
\label{eq:Inv}
\end{equation}
The coefficients $C^{(a)}$ are the appropriate Clebsch-Gordan or equivalent invariant tensors and the label $a$ distinguishes independent singlet contractions when more than one exists. The projection $J=0$ guarantees rotational invariance of the resulting operator.

The field $X$ provides the angular-momentum or internal-symmetry structure required to connect the initial and final representations. Its physical realization may correspond to an elementary mediator, a composite or collective field, an external background, an auxiliary field or a non-dynamical spurion. In particular, when a global quantum number is explicitly violated, $X$ can be assigned a compensating transformation law, such that the corresponding operator is formally invariant under the spurion-extended symmetry \cite{DAmbrosio2002}. Assigning $X$ to a background value then represents the physical symmetry-violating interaction. The construction therefore depends on the representation content and transformation properties of $A$, $B$ and $X$, rather than on their microscopic interpretation.

For the rotational sector, the presence of the singlet contraction requires 
\begin{equation}
\left[
V_{J_f}^{*}\otimes V_{J_i}\otimes V_{J_s}
\right]^{SO(3)}
\neq 0,
\end{equation}
which yields the conventional angular-momentum triangle rule
\begin{equation}
|J_i-J_f|
\leq
J_s
\leq
J_i+J_f.
\label{eq:TriangleRule}
\end{equation}
If the invariant contraction respects parity, the parity rule is
\begin{equation}
P_X=P_fP_i=(-1)^{L_f-L_i}.
\label{eq:ParityRule}
\end{equation}
Analogous rules can also be applied to the remaining internal-symmetry factors of $G$.

Suppressing kinetic and gradient terms that are not needed for the coherent conversions considered below, the relevant effective potential energy density may be written as
\begin{widetext}
\begin{equation}
\begin{split}
\mathscr{L}_{\text{eff}}^{(0)} \equiv& \mathscr{L}_{\text{GL}}^{(A)} + \mathscr{L}_{\text{GL}}^{(B)} + \mathscr{L}_{\text{mix}}^{(AB)} +\mathscr{L}_{\text{int}}^{(ABX)} \\
=& \sum_{J_i}
\left[
\alpha_A^{(J_i)} {\rm Tr}\!\left(A^{(J_i)\dagger}A^{(J_i)}\right)
+
\sum_r
\beta_{A,r}^{(J_i)} I_{A,4,r}^{(J_i)}
\right]+
\sum_{J_f}
\left[
\alpha_B^{(J_f)} {\rm Tr}\!\left(B^{(J_f)\dagger}B^{(J_f)}\right)
+
\sum_r
\beta_{B,r}^{(J_f)} I_{B,4,r}^{(J_f)}
\right]\\
&+\sum_{J_i,J_f,r}
\lambda_{AB,r}^{J_iJ_f}
I_{AB,4,r}^{(J_iJ_f)}+\sum_{J_i, J_f, J_s, a}
\left[
g_{J_i, J_f, J_s, a}e^{i\delta_{J_i, J_f, J_s, a}} F_{J_i, J_f, J_s, a}(\omega)
\left(
B^{(J_f)\dagger}
\otimes
A^{(J_i)}
\otimes
X^{(J_s)}
\right)^{( a)}_{J=0}
+{\rm h.c.}
\right]
\end{split}
\label{eq:generalLeff}
\end{equation}    
\end{widetext}
Here $I_{A,4,r}^{(J_i)}$ and $I_{B,4,r}^{(J_f)}$ denote the independent quartic invariants allowed by the symmetry involving only one sector, while $I_{AB,4,r}^{(J_iJ_f)}$ denotes symmetry preserving quartic invariants involving the two sectors. Thus the first two lines are the generalized Ginzburg-Landau (GL) self-interactions of $A$ and $B$, with $\alpha_A^{(J_i)}$ and $\alpha_B^{(J_f)}$ the quadratic coefficients and $\beta_{A,r}^{(J_i)}$ and $\beta_{B,r}^{(J_f)}$ the corresponding quartic couplings. The coefficients $\lambda_{AB,r}^{J_iJ_f}$ characterize the corresponding mixing strengths between the two sectors.

The final terms encode the coherent conversion channels. For each allowed channel, $g_{J_i,J_f,J_s,a}$ is the magnitude of the effective coupling, and $\delta_{J_i,J_f,J_s,a}$ is its phase, which is assumed to change sign under CP. $F_{J_i,J_f,J_s,a}(\omega)$ is a model-dependent response function which is generally complex. The decomposition of $F_a(\omega)$ introduced above defines its modulus and CP-even phase. Here the full set of channel labels is replaced by the compact index $a$. The variable $\omega$ can be a driving frequency or some other dynamical scale relevant to the particular realization.

In the invariant-channel construction of Sec.~\ref{subsec:IIA}, the operators $\mathcal{I}_a$ do not need to share the same algebraic form as the representative trilinear contraction in Eq.~\eqref{eq:Inv}. Instead each channel is characterized by its winding number $q_a$ which determines the associated Josephson harmonic.

\section{Neutron-antineutron Cooper-pair conversion}
\label{sec:formalism}

\subsection{Invariant conversion channels}
\label{subsec:GL}

As an illustrative application we consider coherent mixing between collective condensate sectors dominated by neutron ${}^{1}S_{0}$ and antineutron ${}^{3}P_{2}$ Cooper-pair order.  
Although neutron ${}^{3}P_{2}$ pairing is well established in the literature (see e.g. \cite{yasui2020coexistence}), the macroscopic antineutron ${}^{3}P_{2}$ condensate is introduced here only as a hypothetical effective sector. The effective description contains two sectors: a Ginzburg-Landau sector governing the condensate amplitudes and branch-energy scales, and an invariant conversion sector generating the phase-dependent Josephson harmonics. These two sectors are then matched onto a reduced two-level Hamiltonian for coherent mixing between the condensate configurations.

For the two-sector system, we use the effective potential energy density
\begin{equation}
\begin{split}
\mathscr L_{\text{eff}}
=&
\alpha_A |A|^2
+
\frac{\beta_A}{2}|A|^4
+
\alpha_B {\rm Tr}(B^\dagger B)
+
\frac{\beta_B}{2}
\left[{\rm Tr}(B^\dagger B)\right]^2
\\
&+
\sum_a
\left[
g_a e^{i\delta_a}F_a(\omega)\mathcal I_a
+
{\rm h.c.}
\right].
\end{split}
\label{eq:GL-eff}
\end{equation}
Here, $A$ is the ${}^{1}S_{0}$ neutron pair order parameter and $B$ is the ${}^{3}P_{2}$ antineutron pair order parameter. The microscopic Ginzburg-Landau functional for ${}^{3}P_{2}$ pairing contains additional tensor invariants and higher order terms~\cite{fujita1972ginzburg,Masuda2016,yasui2019reexamining}. For this phenomenological treatment, we use a minimal radial truncation of the $B$ sector with fixed tensor shape and orientation. Quartic invariant contributions are absorbed into the effective coefficient $\beta_B$, and higher-order terms are neglected. Since the two fields have different angular-momentum structures, the tensor or spurion field $X$ provides the representation content required to form the invariant conversion operators $\mathcal I_a$.

The coefficients $\alpha_A$, $\alpha_B$, $\beta_A$ and $\beta_B$ are the usual GL parameters. For the symmetry-breaking parameter values $\alpha_A<0$, $\alpha_B<0$, $\beta_A,\beta_B>0$, minimization of the uncoupled GL terms leads to the equilibrium condensate amplitudes
\begin{equation}
v_A=\sqrt{\frac{-\alpha_A}{\beta_A}},
\qquad
v_B=\sqrt{\frac{-\alpha_B}{\beta_B}}.
\label{eq:VEVs}
\end{equation}
Following Ref. \cite{yasui2019reexamining}, we write $A=v_A\hat A$ and $B=v_B\hat B$ with ${\rm Tr}(\hat B^\dagger\hat B)=1$, and restrict the tensor condensate to a fixed orientational sector so that only its radial amplitude is kept.

The coefficient $g_a$ characterizes the strength of the $a$-th invariant channel, while $\delta_a$ and $\gamma_a$ denote its CP-odd and CP-even phases, respectively. We only keep the two channels that correspond to the first and second Josephson harmonics. Thus the conversion part of the effective potential energy density is
\begin{equation}
\mathscr L_J
=
g_1F_1(\omega)e^{i\delta_1}\mathcal I_1
+
g_2F_2(\omega)e^{i\delta_2}\mathcal I_2
+
{\rm h.c.}.
\label{eq:LJ-twochannel}
\end{equation}

The first-harmonic channel is the lowest-order conversion invariant:
\begin{equation}
\mathcal I_1
\equiv
\mathcal I_{\rm conv}
=
\left(
B^\dagger\otimes A\otimes X
\right)_{J=0}.
\label{eq:I1-conv}
\end{equation}
For the present application, we take one elementary pair conversion, $nn\rightarrow\bar n\bar n$, to carry $\Delta B_0=-4$. We identify the transfer associated with the $a$-th channel as $\Delta B_a=q_a\Delta B_0$,
so that $\Delta B_1=-4$ and $\Delta B_2=-8$ for the first- and second-harmonic channels, respectively.

The second channel is phenomenologically interpreted here as a coherent double-conversion channel. Distinct symmetry-allowed singlet contractions may have the same multiplicities of $A$, $B^\dagger$, and $X$, and therefore the same winding and baryon-number transfer, while differing in their internal tensor contractions. Schematically, the field content of a second channel may be written as
\begin{equation}
\mathcal I_2
\sim
\left[
A^2\otimes (B^\dagger)^2\otimes X^2
\right]_{J=0},
\end{equation}
with the precise invariant contraction left unspecified. Accordingly, the two channels scale phenomenologically as $|\mathcal I_1|\propto |X|v_Av_B$ and $|\mathcal I_2|\propto |X|^2v_A^2v_B^2$, without requiring the microscopic identity
$\mathcal I_2=\mathcal I_1^2$.

The rotational contraction needs a $J=2$ spurion. Since the two pair sectors have opposite parity, parity conservation requires a parity-odd spurion. A parity-even quadrupolar background would instead generate a parity-violating conversion term. The present phenomenological model does not derive this effective background or coupling from microscopic dynamics.

We adopt the field-transformation convention $A\to e^{2i\alpha}A$, $B_{ij}\to e^{-2i\alpha}B_{ij}$, and $X_{ij}\to e^{-4i\alpha}X_{ij}$. The matter part of the first channel $AB^\dagger$ carries formal baryon charge $+4$ and the spurion $X$ the compensating charge $-4$ in the above convention of field transformations. Thus $\mathcal I_1$ is invariant under the spurion-extended $U(1)_B$. The baryon symmetry in the matter sector is explicitly broken by fixing $X$ to a nondynamical background, thereby allowing the elementary conversion channel together with its Hermitian-conjugate process. The second-harmonic channel contains two elementary conversion units and therefore requires two spurion insertions to provide the compensating transformation law. Fixing the spurion ($X$) to a nondynamical background explicitly breaks ($U(1)_B$) in the matter sector, so the matter-sector baryon number is not conserved despite the formal spurion-extended invariance of the interaction.

The conversion sector produces the two-harmonic Josephson potential after evaluation of the invariant contractions in the coherent condensate background and integration over the effective overlap regions \cite{golubov2004current}:
\begin{equation}
V_J(\Theta)
=
-E_{J,1}\cos\Phi_1
-E_{J,2}\cos\Phi_2,
\label{eq:VJ}
\end{equation}
where
\begin{equation}
\Phi_n
=
n\Theta+\delta_n+\gamma_n,
\qquad n=1,2,
\label{eq:ordinary-phases}
\end{equation}
are the phases of the ordinary conversion harmonics. The corresponding Josephson energies are parametrized as $E_{J,1}=2g_1|X|v_Av_B\mathcal V_1$ and $E_{J,2}=2g_2|X|^2v_A^2v_B^2\mathcal V_2$, with the effective overlap volumes $\mathcal V_1=\eta |F_1|$ and $\mathcal V_2=\eta^2 |F_2|$. Thus $E_{J,1}$ and $E_{J,2}$ contain the coupling strengths, condensate amplitudes, auxiliary-field dependence, response functions, and coherent overlap associated with the first- and second-harmonic channels.

The generalized Josephson phase current is obtained directly from the phase derivative of the effective potential
\begin{equation}
J(\Theta)
\equiv
\frac{\partial V_J}{\partial\Theta},
\label{eq:J-def}
\end{equation}
which gives \cite{golubov2004current,goldobin2007josephson}
\begin{equation}
J(\Theta)
=
E_{J,1}\sin(\Theta+\delta_1+\gamma_1)
+
2E_{J,2}\sin(2\Theta+\delta_2+\gamma_2).
\label{eq:J}
\end{equation}
The factor of two in front of the second term follows directly from the winding of the second harmonic.

The baryon-number transfer for each harmonic can be counted channel by channel. Using the transfer assignment defined above, $\Delta B_n=q_n\Delta B_0$, the baryon-number Josephson current is \cite{smerzi1997quantum,raghavan1999coherent}
\begin{equation}
\begin{split}
I_B
&\equiv
\frac{d\langle\hat B\rangle}{dt}
=
-\frac{1}{\hbar}
\sum_{n=1}^{2}
\Delta B_n E_{J,n}\sin\Phi_n\\
&=
-\frac{\Delta B_0}{\hbar}
\sum_{n=1}^{2}
q_n E_{J,n}\sin\Phi_n\\
&=
-\frac{\Delta B_0}{\hbar}J(\Theta).  
\label{eq-baryon-current-expr}
\end{split}
\end{equation}
No additional multiplicity factor should be introduced in the second-harmonic term, since the winding factor is already included in Eq.~\eqref{eq-baryon-current-expr}.

Two quantities are particularly useful in characterizing the interference between the two channels. The relative interference phase between the two harmonics is
\begin{equation}
D
\equiv
\Phi_2-\Phi_1
=
\Theta+\delta_2-\delta_1+\gamma_2-\gamma_1.
\label{eq:D}
\end{equation}
The harmonic ratio
\begin{equation}
h_J
\equiv
\frac{E_{J,2}}{E_{J,1}}
\label{eq:rJ}
\end{equation}
characterizes the relative strength of the second harmonic channel. These two quantities give a compact description of the phase and amplitude structure governing two-channel interference. In the next subsection, these Josephson amplitudes and phases are projected onto the reduced two-state subspace. The resulting off-diagonal matrix element determines the collective transition probability and oscillation timescale.

\subsection{Reduced two-level Hamiltonian}
\label{subsec:Hamiltonian}

We project the effective theory onto two normalized collective condensate states, $|A\rangle$ and $|B\rangle$, dominated by neutron ${}^{1}S_0$ and antineutron ${}^{3}P_2$ pairing, respectively. These states span the reduced Hilbert space
\begin{equation}
\mathcal H_{\rm red}
=
\operatorname{span}\bigl\{|A\rangle,|B\rangle\bigr\}.
\end{equation}

We will use the compact labels $|A\rangle$ and $|B\rangle$ below. They represent dressed many-body condensate configurations characterized primarily by the corresponding order parameters, rather than exact two-particle Fock states of fixed baryon number. After the low-energy projection, these states may contain components with different baryon numbers and may be dressed by the baryon-number-violating interaction and by degrees of freedom that have been integrated out. We assume that collective fluctuations of higher energy amplitude can be either suppressed or absorbed in the effective low energy parameters. Hence a state in the reduced sector can be expressed as
\begin{equation}
|\Psi(t)\rangle
=
c_A(t)|A\rangle+c_B(t)|B\rangle .
\end{equation}
The two basis states describe the configurations of coherent order parameters and do not necessarily correspond to two independently realized bulk phases. The present Hermitian two-state treatment is an idealized coherent limit, and does not explicitly include antineutron absorptive widths or neutron-antineutron optical-potential differences induced by the medium. These effects are well-known to strongly modify the standard single particle $n$-$\bar n$ conversion in matter~\cite{phillips2016neutron}.

Analogously to the standard two-level Hamiltonian used for single-particle $n$-$\bar n$ oscillations \cite{mohapatra2009neutron,phillips2016neutron}, the resulting projected dynamics is phenomenologically represented by the two-level Hamiltonian
\begin{equation}
H_{\rm eff}(\Theta)
=
\begin{pmatrix}
E_0+\dfrac{1}{2}\Delta E_{\rm eff}
&
M_{\rm eff}(\Theta)
\\[2mm]
M_{\rm eff}^{*}(\Theta)
&
E_0-\dfrac{1}{2}\Delta E_{\rm eff}
\end{pmatrix}.
\label{eq:Heff0}
\end{equation}
The common energy $E_0$ contains phase-independent contributions shared by the two configurations and contributes only an overall phase to the time evolution. Thus it can be subtracted without affecting the conversion probability. The dynamics is controlled by the diagonal detuning $\Delta E_{\rm eff}$, which quantifies the residual branch mismatch, and the off-diagonal amplitude $M_{\rm eff}(\Theta)$, which describes coherent conversion between the two configurations.

Eq.~\eqref{eq:Heff0} is not an independent microscopic model. Rather, it is a simplified low-energy effective description derived by matching the branch energies and invariant conversion channels of the effective field theory to $\mathcal H_{\rm red}$. The matching naturally splits into a diagonal sector dominated by the branch energy mismatch and an off-diagonal sector dominated by the projected conversion channels.

The diagonal branch energies can be written as
\begin{equation}
E_A^{\rm eff}(\Theta)
=
-\mathcal V_A
\frac{\alpha_A^2}{2\beta_A}
+
\Sigma_A(\Theta),
\label{eq:EAeff}
\end{equation}
and
\begin{equation}
E_B^{\rm eff}(\Theta)
=
-\mathcal V_B
\frac{\alpha_B^2}{2\beta_B}
+
\Sigma_B(\Theta),
\label{eq:EBeff}
\end{equation}
where $\mathcal V_A$ and $\mathcal V_B$ are the coherent volumes for the two branches, and $\Sigma_A$ and $\Sigma_B$ parametrize possible residual interaction induced diagonal shifts. In the minimal implementation adopted here, we set $\Sigma_A(\Theta) = \Sigma_B(\Theta) = 0$.

We parameterize the matching of the branch-energy difference onto the reduced Hamiltonian by
\begin{equation}
\Delta E_{\rm eff}
=
\kappa_{0}\Delta E_{\rm GL}
=
\kappa_{0}
\left(
E_A^{\rm eff}-E_B^{\rm eff}
\right),
\label{eq:detuning}
\end{equation}
where $\kappa_{0}$ is a dimensionless phenomenological matching coefficient. It follows that
\begin{equation}
\Delta E_{\rm eff}
=
\kappa_{0}
\left(
-\mathcal V_A\frac{\alpha_A^2}{2\beta_A}
+
\mathcal V_B\frac{\alpha_B^2}{2\beta_B}
\right).
\label{eq:detuning-explicit}
\end{equation}
With this minimal choice, $\Delta E_{\rm eff}$ does not have any explicit dependence on $\Theta$. The phase dependence of the reduced dynamics thus enters through the off-diagonal conversion amplitude.

The small benchmark value of $\kappa_{0}$ should not be interpreted as a fundamental microscopic coupling. Instead, it parametrizes the matching between the Ginzburg-Landau branch energy difference and the residual diagonal detuning of the normalized two-state sector.  The effective low-energy level splitting can be further modified by projection onto the coherent subspace and by elimination of higher-energy degrees of freedom \cite{appelquist1975infrared,burgess2007introduction}. In the construction of the reduced description, common background contributions are removed and the residual detuning may be substantially smaller than the underlying branch-energy scale.
These effects are not calculated microscopically here but are encoded phenomenologically in $\kappa_{0}$.

To quantify the relative importance of diagonal detuning and coherent mixing we define the reference matching scale
\begin{equation}
\kappa_{0}^{0}
\equiv
\frac{2|M_{\rm eff}^{0}|}
{|\Delta E_{\rm GL}^{0}|},
\label{eq:lambda0}
\end{equation}
where the superscript $0$ denotes the benchmark configuration. 
With this definition, we have
\begin{equation}
\frac{|\Delta E_{\rm eff}|}
{2|M_{\rm eff}^{0}|}
\simeq
\frac{\kappa_{0}}{\kappa_{0}^{0}}.
\end{equation}
In the benchmark normalization, $\kappa_{0}/\kappa_{0}^{0}$ is then a convenient dimensionless measure of the competition between diagonal detuning and coherent mixing. The regime $\kappa_{0}/\kappa_{0}^{0}\ll1$ is mixing dominated and near-resonant, and $\kappa_{0}/\kappa_{0}^{0}\gg1$ is detuning dominated. For the benchmark parameters used here, the reference scale is of order $\kappa_{0}^{0}\sim10^{-64}$. This tiny value is a phenomenological residual-detuning scale associated with the low-energy matching procedure, not a fundamental coupling predicted from first principles. The microscopic determination of $\kappa_{0}$ is out of the scope of the present effective description.

We then match the two invariant conversion channels to the off-diagonal part of the collective two-state Hamiltonian. The Josephson energies $E_{J,1}$ and $E_{J,2}$ quantify the macroscopic amplitudes of the single- and double-conversion harmonics. An additional projection is required to obtain the corresponding matrix elements between normalized collective branch states. We thus define
\begin{equation}
M_{\rm eff}(\Theta)
=
\langle A|H_{\rm conv}|B\rangle
=
M_1(\Theta)+M_2(\Theta),
\end{equation}
where $M_1$ and $M_2$ are the projected contributions of the first- and second-harmonic channels, respectively.

This collective-state interpretation is essential for the second channel. If $|A\rangle$ and $|B\rangle$ were exact baryon number eigenstates differing only by $\Delta B=-4$, then a microscopic operator carrying $\Delta B_2=-8$ would have a vanishing direct matrix element between them by the corresponding charge sector selection rule. The present basis does not consist of two-particle states with definite baryon number. Instead, $P_{\rm red}H_{\rm conv}P_{\rm red}$ couples dressed collective condensate branches, while the number-resolved microscopic structure is absorbed into the effective matching coefficients.

We thus parameterize the projected mixing amplitude as 
\begin{equation}
M_{\rm eff}(\Theta)
=
\frac{\kappa_1E_{J,1}}{2}
e^{i(\Theta+\delta_1+\gamma_1)}
+
\frac{\kappa_2E_{J,2}}{2}
e^{i(2\Theta+\delta_2+\gamma_2)}.
\label{eq:Meff}
\end{equation}
The coefficients $\kappa_n$ encode the corrections due to degrees of freedom that are not explicitly included in $\mathcal H_{\rm red}$, such as normalized collective-state overlaps, angular-momentum and tensor projection factors, and overlaps between the relevant baryon-number components. 
If the second channel is suppressed by a microscopic selection rule or an approximately sharp baryon-number projection, then we would have $\kappa_2\rightarrow0$. The benchmark choice $\kappa_1=\kappa_2=1$ simply assumes no additional overlap suppression and should not be interpreted as a microscopic prediction.

The physically relevant mixing strength is then
\begin{equation}
\begin{split}
|M_{\rm eff}(\Theta)|^2
={}&
\frac{\kappa_1^2E_{J,1}^2}{4}
+
\frac{\kappa_2^2E_{J,2}^2}{4}
\\
&+
\frac{\kappa_1\kappa_2E_{J,1}E_{J,2}}{2}
\cos(\Phi_2-\Phi_1).
\end{split}
\label{eq:Meff-square}
\end{equation}
The first two terms correspond to the individual contributions of the two conversion channels, while the last term describes their coherent interference. The second harmonic not only adds an extra mixing contribution, but also leads to a phase-dependent modulation of $|M_{\rm eff}|$ due to interference with the first harmonic. Therefore, the reduced Hamiltonian translates the invariant multi-harmonic structure into the avoided crossings, transition probabilities, oscillation timescales, and CP-sensitive probability observables discussed below.

The interference term in Eq.~\eqref{eq:Meff-square} arises at the level of the projected collective branches. Microscopic amplitudes that lead to mutually orthogonal final states with sharply different baryon number would not interfere in an exclusive number resolved measurement. Here, however, $M_1$ and $M_2$ are amplitudes of transitions between the same two dressed collective states contained in $\mathcal H_{\rm red}$. The cross term in $|M_{\rm eff}|^2$ is therefore an interference between single and double conversion contributions after collective low-energy projection, not an interference between different exclusive fixed baryon number final states.

In the matched two-level Hamiltonian, the transition dynamics is controlled by the competition between the diagonal detuning $\Delta E_{\rm eff}$ and the coherent off-diagonal mixing amplitude $M_{\rm eff}(\Theta)$. For fixed model parameters and a collective phase $\Theta$ that remains constant over the conversion interval, we define
\begin{equation}
\Omega
=
\sqrt{
\left(\frac{\Delta E_{\rm eff}}{2}\right)^2
+
|M_{\rm eff}|^2
}.
\label{eq:Omega}
\end{equation}
The eigenenergies of the reduced Hamiltonian are given by 
\begin{equation}
E_{\pm}
=
E_0\pm\Omega,
\label{eq:reduced-eigenvalues}
\end{equation}
which shows a level splitting of $2\Omega$.

For an initial state localized on one branch, the conversion probability has the usual two-level form \cite{mohapatra1980phenomenology,arndt1981neutron,mohapatra2009neutron,phillips2016neutron}
\begin{equation}
P(t)
=
P_{\max}
\sin^2\left(\frac{t}{t_{\rm osc}}\right),
\label{eq:P}
\end{equation}
where
\begin{equation}
P_{\max}
=
\frac{|M_{\rm eff}|^2}
{\big(\Delta E_{\rm eff}/2\big)^2+|M_{\rm eff}|^2}
\label{eq:Pmax}
\end{equation}
and
\begin{equation}
t_{\rm osc}
=
\frac{1}{\Omega}
=
\frac{1}
{\sqrt{
(\Delta E_{\rm eff}/2)^2+|M_{\rm eff}|^2
}}.
\label{eq:tosc}
\end{equation}
In these expressions natural units, $\hbar=1$, are implied.

In the collective reduction, $P(t) \equiv P_{A\rightarrow B}(t)$ is the probability that a system prepared in one reduced condensate branch to be found in the other branch at time $t$ Thus it is the transition probability between collective branches, rather than the probability for a single isolated $nn$ pair to undergo a uniquely specified microscopic baryon-number changing transition. This distinction is necessary because $M_{\rm eff}$ contains contributions associated with different baryon-number transfers. Thus $P(t)$ alone does not suffice to determine the amount of baryon number transfer. The latter is described by $\langle\hat B\rangle$ and its rate of change $I_B=d\langle\hat B\rangle/dt$.

The quantity $P_{\max}$ is the maximum branch-conversion probability. In natural units, $t_{\rm osc}=1/\Omega$ is the characteristic coherent-mixing timescale between the two reduced branches. Using the convention $P(t)=P_{\max}\sin^2(t/t_{\rm osc})$, the period of the probability oscillation is given by $T_P=\pi t_{\rm osc}$ and the first maximum occurs at $t=\pi t_{\rm osc}/2$. Therefore, $t_{\rm osc}$ must be understood as a characteristic oscillation timescale and not as the full oscillation period. For the near-resonant case $|\Delta E_{\rm eff}|\ll2|M_{\rm eff}|$, collective mixing dominates and $P_{\max}\rightarrow1$, whereas for $|\Delta E_{\rm eff}|\gg2|M_{\rm eff}|$ the diagonal mismatch strongly suppresses the maximum branch-conversion probability.

Conventional free-neutron searches constrain the single-particle $n$-$\bar n$ oscillation time $\tau_{n\bar n}$~\cite{BaldoCeolin1994}, while intranuclear searches constrain a bound-neutron conversion lifetime that can be converted to a limit on $\tau_{n\bar n}$ via a nuclear suppression factor~\cite{Abe2021}. The quantity $t_{\rm osc}$ instead characterizes collective Cooper-pair branch dynamics. It cannot be identified directly with $\tau_{n\bar n}$ or constrained by these experimental limits without a microscopic matching calculation.

\subsection{CP-conjugate phase structure}
\label{subsec:CP}

Next, we construct the CP-conjugate dynamics by applying the general channel transformation in Eq.~\eqref{eq:CP-channel-transform} to the two-harmonic realization, where $q_n=n$ with $n=1, 2$. The CP-odd phases change sign, $\delta_n\to-\delta_n$, while the CP-even channel phases remain unchanged, $\gamma_n\to\gamma_n$ \cite{branco1999violation,PDG2026}. Therefore, the CP-conjugate harmonic phases are as follows:
\begin{equation}
\bar{\Phi}^{\rm CP}_n
=
n(\zeta-\Theta)-\delta_n+\gamma_n,
\qquad n=1,2 .
\label{eq:CP-harmonic-phase}
\end{equation}

For convenience, we introduce
\begin{equation}
\chi_n
\equiv
-\bar{\Phi}^{CP}_n
=
n(\Theta-\zeta)+\delta_n-\gamma_n,
\label{eq:chi}
\end{equation}
so that $\Theta$ enters the CP-conjugate expressions with the same sign convention as in the ordinary process. The CP-conjugate Josephson potential and phase current are given by
\begin{equation}
\bar V_J^{CP}
=
-E_{J,1}\cos\chi_1
-E_{J,2}\cos\chi_2,
\label{eq:VJCP}
\end{equation}
and
\begin{equation}
\bar J^{CP}
=
E_{J,1}\sin\chi_1
+
2E_{J,2}\sin\chi_2.
\label{eq:JCP}
\end{equation}
Likewise, the projection of the two CP-conjugate conversion channels on the reduced two-state subspace yields
\begin{equation}
\bar M_{\rm eff}^{CP}
=
\frac{\kappa_1E_{J,1}}{2}e^{-i\chi_1}
+
\frac{\kappa_2E_{J,2}}{2}e^{-i\chi_2}.
\label{eq:MCP-general}
\end{equation}
Its magnitude is
\begin{equation}
|\bar M_{\rm eff}^{CP}|^2
=
\frac{\kappa_1^2E_{J,1}^2}{4}
+
\frac{\kappa_2^2E_{J,2}^2}{4}
+
\frac{\kappa_1\kappa_2E_{J,1}E_{J,2}}{2}
\cos\bar D,
\label{eq:MCP-square-general}
\end{equation}
where
\begin{equation}
\bar D
\equiv
\chi_2-\chi_1
=
\Theta-\zeta+\delta_2-\delta_1+\gamma_1-\gamma_2.
\label{eq:Dbar-general}
\end{equation}
Thus, as in the ordinary case, the physically relevant CP-conjugate mixing strength depends on coherent interference between the first- and second-harmonic channels.

We adopt a phase-alignment prescription that aligns the first harmonic of the ordinary and CP-conjugate descriptions. In prescription I, we choose $\zeta_I=-2\gamma_1$, which aligns the first harmonic of the ordinary and CP-conjugate descriptions. Then Eq.~\eqref{eq:chi} gives
\begin{equation}
\bar{D}^{I}
=
\chi_{2}^{I}-\chi_{1}^{I}
=
\Theta+\delta_2-\delta_1+3\gamma_1-\gamma_2.
\label{eq:DbarI}
\end{equation}
This explicitly makes the phases aligned in the first harmonic ($\chi_1^{I}=\Phi_1$) and leaves the remaining phases mismatched in the second harmonic. For comparison, the alternative choice $\zeta_{II}=-\gamma_2$ would instead align the second harmonic, but this prescription is not used in the numerical analysis below.

Changing $\zeta$ while keeping $\Theta$, $\delta_n$, and $\gamma_n$ fixed numerically is not a pure change of convention, because the relative interference phase $\bar D$ generally changes. We therefore adopt prescription I, $\zeta=\zeta_I=-2\gamma_1$, as the phase-alignment rule throughout the numerical analysis below and, for notational simplicity, omit the superscript $I$ in all subsequent discussions.

For comparison of baryon-number transfer rates, we define the elementary CP-conjugate transfer by: $\Delta\bar B_0=+4$ and $\Delta\bar B_n=q_n\Delta\bar B_0$, so that $\Delta\bar B_1=+4$ and $\Delta\bar B_2=+8$. Then the CP-conjugate baryon-number current may be written as
\begin{equation}
\bar I_B^{CP}
=
-\frac{1}{\hbar}
\sum_{n=1}^{2}
\Delta\bar B_n E_{J,n}\sin\chi_n
=
-\frac{\Delta\bar B_0}{\hbar}
\bar J^{CP}.
\end{equation}
The factors $q_n$ entering $\bar J^{CP}$ thus already include the channel-dependent baryon-number transfer.

The CP-conjugate process obeys the same reduced two-level dynamics as the ordinary process. In the minimal implementation considered here, $\Delta E_{\rm eff}$ is CP even and is therefore unchanged, while $M_{\rm eff}$ is replaced by $\bar M_{\rm eff}^{\rm CP}$ defined in Eq.~\eqref{eq:MCP-general}. Accordingly, $\bar\Omega$, $\bar P_{\max}$, $\bar t_{\rm osc}$, and $\bar P(t)$ follow directly from Eqs.~\eqref{eq:Omega} and \eqref{eq:P}-\eqref{eq:tosc} under the replacement $M_{\rm eff}\rightarrow\bar M_{\rm eff}^{\rm CP}$.

We define the CP-sensitive probability asymmetry between the ordinary and CP-conjugate transition probabilities as
\begin{equation}
A_{CP}^{P}(t)
=
\frac{
P(t)-\bar P(t)
}{
P(t)+\bar P(t)
}.
\label{eq:ACP-P}
\end{equation}
This observable is sensitive to differences in both the oscillation amplitude and the oscillation frequency.

A particularly transparent limit is obtained for times short compared to both oscillation scales, $t\ll t_{\rm osc}$ and $t\ll\bar t_{\rm osc}$. In this regime, $P(t)\simeq |M_{\rm eff}|^2t^2$ and $\bar P(t)\simeq
|\bar M_{\rm eff}^{CP}|^2t^2$, in natural units, and the common time dependence cancels from the
asymmetry:
\begin{equation}
A_{CP,\rm short}^{P}
=
\frac{
|M_{\rm eff}|^2
-
|\bar M_{\rm eff}^{CP}|^2
}{
|M_{\rm eff}|^2
+
|\bar M_{\rm eff}^{CP}|^2
}.
\label{eq:ACP-P-short}
\end{equation}
The short-time asymmetry is therefore a direct comparison of the squared mixing amplitudes and at this order has no explicit dependence on the diagonal detuning.

To compare current magnitudes, we define
\begin{equation}
A_{CP}^{|J|}
=
\frac{
|J|-|\bar J^{CP}|
}{
|J|+|\bar J^{CP}|
}.
\label{eq:ACP-J}
\end{equation}
The absolute values make the comparison insensitive to the current signs and isolate differences in the magnitudes of the ordinary and CP-conjugate coherent responses.

For the coherent states compared under the adopted phase-alignment prescription, $A_{\rm CP}^{P}$ and $A_{\rm CP}^{|J|}$ quantify differences between the ordinary and CP-conjugate responses. A nonzero value should thus be interpreted as a CP-sensitive response asymmetry but does not represent a rephasing-invariant signature of intrinsic CP violation. In particular, the CP-even relative channel phases and the preparation of a collective phase can contribute to the response difference. The dependence on $\Delta_{\rm odd}$ tests the explicit odd-phase contribution. Possible CP-violation associated with the condensate phase $\Theta$ requires a separate analysis of its dynamics and preparation.

Under the adopted phase-alignment prescription, the probability and current-magnitude asymmetries probe complementary aspects of the same multi-harmonic interference. The probability asymmetry quantifies the difference in the conversion probabilities of the two collective branches, while the current asymmetry quantifies the same difference in the macroscopic Josephson response. The probability asymmetry should be viewed as a CP-sensitive observable for transitions between collective branches rather than the asymmetry of a uniquely specified microscopic $\Delta B=-4$ event. In both cases the physical CP sensitivity is determined by the relative phase structure of the projected conversion channels and not by an isolated CP-odd or channel phase.

We now specify the reference parameters and scan conventions used for the numerical analysis.  The values $\mathcal V_A = \mathcal V_B = \mathcal V_1 =10^{-3}\ {\rm MeV}^{-3}$, $\mathcal V_2=10^{-6}\ {\rm MeV}^{-3}$ are illustrative phenomenological benchmarks for exploring the dimensionless structure of the effective model. For the adopted benchmark, the reference scale $\kappa_{0}^{0}=2|M_{\rm eff}^{0}|/|\Delta E_{\rm GL}^{0}|$ is also of order $10^{-64}$ . The choices of benchmarks are illustrative and are not from microscopic calculations or experimental data.

To separate parameter dependence from the absolute benchmark scales, we express the scans in terms of dimensionless ratios of the GL parameters, condensate amplitudes, harmonic strengths, and matching scales. Here, a superscript $0$ denotes the corresponding benchmark value. We use separate normalizations of $\Delta E_{\rm eff}$ and $|M_{\rm eff}|$ to display the universal two-level spectrum and the change from mixing-dominated to detuning-dominated behavior.

We normalize the Josephson currents by the benchmark value $E_{J,1}^0$ of the first-harmonic energy, yielding $J/E_{J,1}^0$ and $\bar{J}^{CP}/E_{J,1}^0$, rather than using parameter-dependent normalization factors. Hence, deviations in the normalized curves are due to the model parameters and not to the normalization convention.

Unless otherwise stated, only the quantity assigned to a plotting axis is varied while the remaining independent inputs are fixed at their benchmark values. Whenever an independent model parameter is scanned, quantities that depend on it are recalculated according to the definitions given above. If derived dimensionless combinations such as $v_A/v_A^0$, $v_B/v_B^0$, or $E_{J,2}/E_{J,1}$ are used as effective scan coordinates, the underlying parameters are modified according to the definition of that scan. Thus algebraically dependent quantities are not varied independently.

We perform the numerical analysis from the reduced two-level dynamics to the multi-harmonic interference observables. We first examine the spectrum and oscillation dynamics, then study the dependence on the harmonic ratio and relative phases. We subsequently compare the ordinary and CP-conjugate currents and asymmetries, and finally express the currents as channel-resolved baryon-number transfer rates.

Although the analytical expressions can be given with various phase-alignment prescriptions, the numerical CP-conjugate illustrations below use prescription I unless explicitly stated otherwise. This sequence follows the construction from the invariant channels to the reduced dynamics, CP-sensitive observables, and baryon-number currents.

\section{Results and Discussion}
\label{sec:results-discussion}

\subsection{Spectrum and oscillation dynamics}

\begin{figure}[t] 
\centering
\includegraphics[scale=0.99,width=0.99\linewidth]{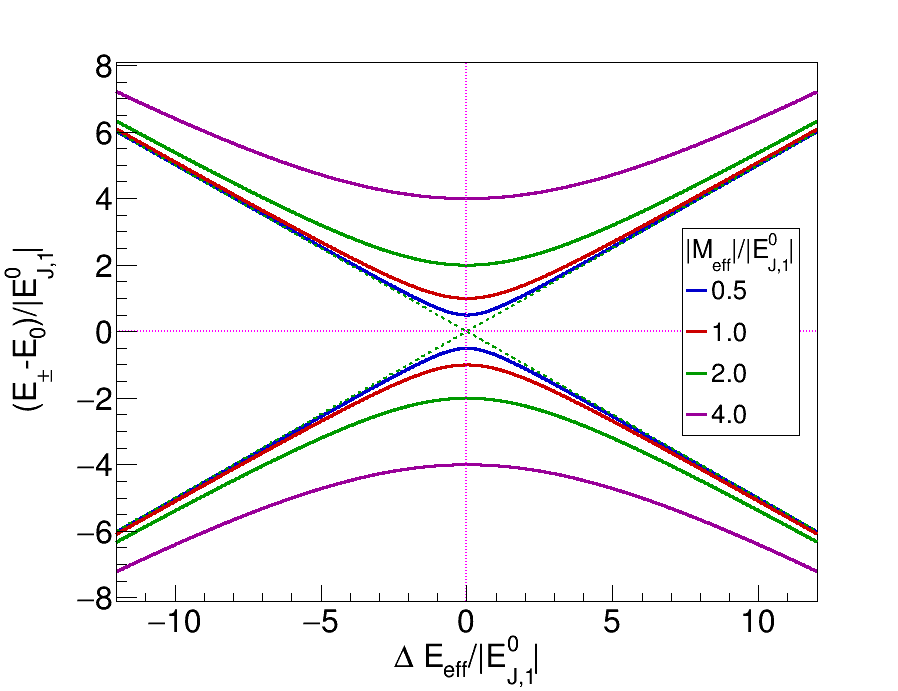}
\caption{Dimensionless spectrum with an avoided crossing of the effective two-level Hamiltonian for several values of $|M_{\rm eff}|/|E_{J,1}^{0}|$. A larger coherent conversion amplitude widens the minimum gap at $\Delta E_{\rm eff}=0$, while the interacting branches approach the uncoupled gray trajectories far from resonance. (Color online)}
\label{fig:two_level_avoided_crossing}
\end{figure}

Figure~\ref{fig:two_level_avoided_crossing} shows the dimensionless eigenvalue spectrum of the effective two-level Hamiltonian as a function of the normalized detuning $\Delta E_{\rm eff}/|E_{J,1}^{0}|$ for several values of the normalized conversion matrix element $|M_{\rm eff}|/|E_{J,1}^{0}|$. The eigenvalues are those of Eq.~\eqref{eq:reduced-eigenvalues}. The two levels cross at $\Delta E_{\rm eff}=0$ in the uncoupled limit, represented by the gray dashed lines in Fig.~\ref{fig:two_level_avoided_crossing}. The finite value of $|M_{\rm eff}|$ gives rise to the characteristic avoided crossing. The upper and lower branches appear at $(E_{\pm}-E_0)/|E_{J,1}^{0}|=\pm0.5,\pm1,\pm2,$ and $\pm4$ for $|M_{\rm eff}|/|E_{J,1}^{0}|=0.5,1,2,$ and $4$, respectively at resonance, showing that the minimum level separation increases with the coherent conversion amplitude. Away from resonance, the interacting branches tend gradually to the uncoupled trajectories, indicating that the off-diagonal conversion term is relatively weak when $|M_{\rm eff}| \ll |\Delta E_{\rm eff}|$. The spectrum is symmetric under $\Delta E_{\rm eff}\rightarrow-\Delta E_{\rm eff}$ and the upper and lower branches are symmetric about $E_0$, as expected for the reduced two-state Hamiltonian.

Figure~\ref{fig:two_level_avoided_crossing} provides the coherent mixing between the neutron- and antineutron-dominated collective branches through $M_{\rm eff}$. In particular, the finite avoided-crossing gap demonstrates that the Josephson-induced conversion interaction lifts the degeneracy that would otherwise occur between the two effective branches. The widening of the gap with increasing $|M_{\rm eff}|$ reveals the stronger off-diagonal mixing in the reduced Hamiltonian. Since both axes are normalized by $|E_{J,1}^{0}|$, the figure removes the absolute energy scale and allows different effective mixing strengths to be compared directly. The plotted values of $|M_{\rm eff}|/|E_{J,1}^{0}|$ should not be interpreted as four independent benchmark predictions, but rather as representative scans over the effective mixing strength.

\begin{figure}[t] 
\centering
\includegraphics[scale=0.99,width=0.99\linewidth]{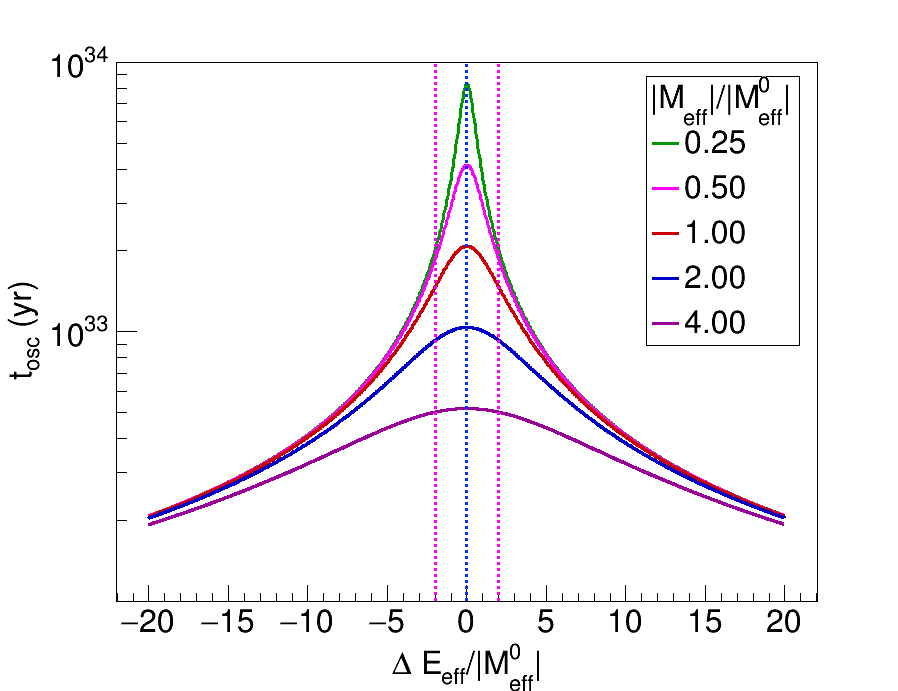}
\caption{Characteristic oscillation timescale $t_{\rm osc}$ as a function of the normalized detuning $\Delta E_{\rm eff}/|M_{\rm eff}^{0}|$ for several values of $|M_{\rm eff}|/|M_{\rm eff}^{0}|$. The curves have a maximum at resonance and decrease with increasing $|\Delta E_{\rm eff}|$. They show that stronger coherent mixing shortens the oscillation timescale and broadens the near-resonant region. (Color online)}
\label{fig:two_level_tosc_detuning}
\end{figure}

Figure~\ref{fig:two_level_tosc_detuning} shows the generic two-level dependence of the oscillation timescale on the detuning and mixing. According to Eq.~\eqref{eq:tosc}, $t_{\rm osc}$ peaks at resonance, where the level splitting is smallest, and decreases as $|\Delta E_{\rm eff}|$ grows. Increasing $|M_{\rm eff}|$ lowers the resonant peak and broadens the region in which coherent mixing dominates the splitting. As emphasized earlier, decreasing $t_{\rm osc}$ away from resonance does not imply more efficient conversion, because the same detuning suppresses $P_{\max}$.

\begin{figure}[t] 
\centering
\includegraphics[scale=0.99,width=0.99\linewidth]{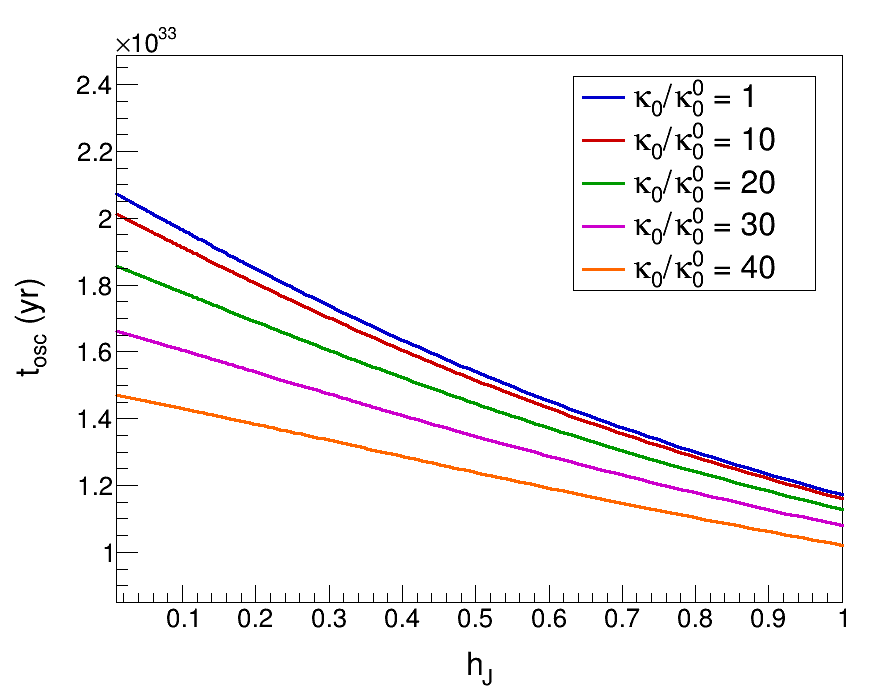}
\caption{Characteristic oscillation time $t_{\rm osc}$ as a function of the harmonic ratio $E_{J,2}/E_{J,1}$ for several values of $\kappa_{0}/\kappa_{0}^{0}$. Constructive two-harmonic mixing shortens $t_{\rm osc}$, while the convergence of the curves at large $E_{J,2}/E_{J,1}$ signals decreasing sensitivity to the diagonal detuning. (Color online)} 
\label{fig:tosc_EJratio}
\end{figure}

Figure~\ref{fig:tosc_EJratio} shows that $t_{\rm osc}$ decreases monotonically with increasing $E_{J,2}/E_{J,1}$ for all values of $\kappa_{0}/\kappa_{0}^{0}$ considered. The decrease is more pronounced at smaller $\kappa_{0}/\kappa_{0}^{0}$, while the oscillation timescale remains of order $10^{33}\ {\rm yr}$ throughout the displayed range. The decrease in $t_{\rm osc}$ follows from the enhancement of the effective mixing amplitude as the second harmonic becomes stronger. For the benchmark phases, $\cos D>0$, so the two harmonic contributions interfere constructively and $|M_{\rm eff}|$ increases with $E_{J,2}/E_{J,1}$, leading to a shorter oscillation timescale.

At fixed $E_{J,2}/E_{J,1}$, increasing $\kappa_{0}/\kappa_{0}^{0}$ also lowers $t_{\rm osc}$ because the diagonal detuning $\Delta E_{\rm eff}$ increases the eigenvalue splitting of the effective two-level system. The gradual convergence of the curves at large $E_{J,2}/E_{J,1}$ indicates that the coherent mixing term increasingly dominates the oscillation scale, thereby reducing its relative sensitivity to the detuning matching coefficient $\kappa_{0}$. A shorter oscillation time caused by a larger detuning should not, however, be interpreted as a larger conversion probability, since the same detuning can suppress $P_{\max}$.

The harmonic structure of the Josephson interaction and the branch-energy mismatch jointly determine the collective mixing. In particular, increasing the second-harmonic contribution strengthens the effective mixing and shortens the characteristic timescale ($\sim 10^{33}$ yr) for the benchmark phases considered here.

\begin{figure}[t] 
\centering
\includegraphics[scale=0.99,width=0.99\linewidth]{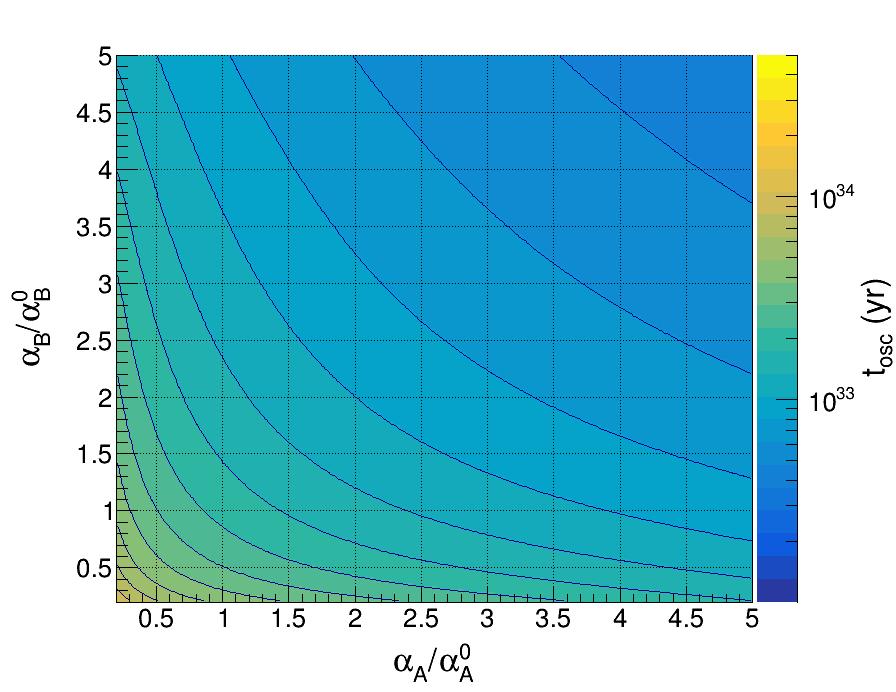}
\caption{Oscillation timescale $t_{\rm osc}$ as a function of $\alpha_A/\alpha_A^0$ and $\alpha_B/\alpha_B^0$. Increasing the magnitudes of the negative quadratic coefficients enhances the coherent conversion amplitude, and thus shortens $t_{\rm osc}$.  (Color online)}
\label{fig:tosc-alphaA-alphaB}
\end{figure}

\begin{figure}[t] 
\centering
\includegraphics[scale=0.99,width=0.99\linewidth]{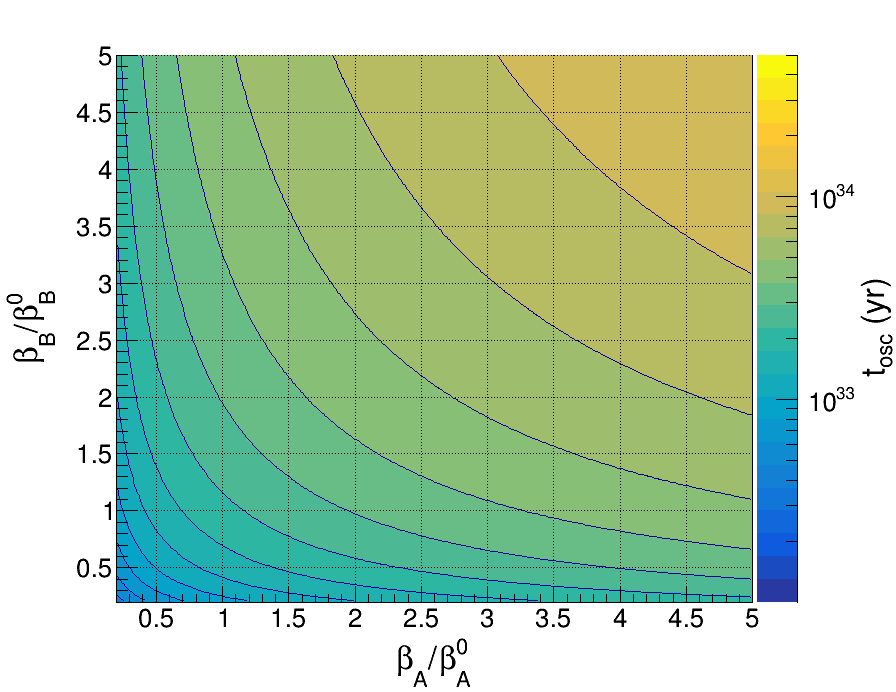}
\caption{Oscillation timescale $t_{\rm osc}$ as a function of $\beta_A/\beta_A^0$ and $\beta_B/\beta_B^0$. Increasing the quartic coefficients reduces the condensate amplitudes and increases the characteristic coherent oscillation timescale.  (Color online)}
\label{fig:tosc-betaA-betaB}
\end{figure}

The oscillation timescale displayed in Figures~\ref{fig:tosc-alphaA-alphaB} and~\ref{fig:tosc-betaA-betaB} is controlled jointly by the condensate amplitudes in Eq.~\eqref{eq:VEVs}, the detuning in Eq.~\eqref{eq:detuning-explicit}, and the two-level timescale in Eq.~\eqref{eq:tosc}. These relations provide the physical link between the Ginzburg-Landau condensate structure and the characteristic coherent oscillation timescale.

Figure~\ref{fig:tosc-alphaA-alphaB} shows that $t_{\rm osc}$ decreases monotonically when either $\alpha_A/\alpha_A^0$ or $\alpha_B/\alpha_B^0$ is increased. Because the benchmark quadratic coefficients are negative, increasing these positive ratios increases $|\alpha_A|$ and $|\alpha_B|$, enlarges the condensate amplitudes, and enhances both Josephson harmonics and hence $|M_{\rm eff}|$. The longest times occur near the lower-left corner, whereas the shortest times occur when both quadratic scales are enhanced. Numerically, the oscillation timescale decreases from the order of $10^{34}$ yr to the order of $10^{32}$ yr over the displayed parameter range. The curved contours indicate that increasing one condensate amplitude can partly compensate for a smaller increase in the other. Their slight asymmetry arises from the unequal benchmark branch parameters and the additional contribution from $\Delta E_{\rm eff}$.

Figure~\ref{fig:tosc-betaA-betaB} exhibits the opposite trend: $t_{\rm osc}$ increases as either $\beta_A/\beta_A^0$ or $\beta_B/\beta_B^0$ increases. Increasing the quartic coefficients for fixed negative quadratic coefficients decreases the equilibrium condensate amplitudes $v_A$ and $v_B$, suppressing the coherent matrix element and slowing the conversion. Numerically, the oscillation timescale increases from the order of $10^{33}$ yr to the order of $10^{34}$ yr over the displayed parameter range. The closer contours at small $\beta_A$ and $\beta_B$ indicate greater sensitivity to the quartic coefficients. At larger $\beta_A$ and $\beta_B$, the weaker coherent mixing produces a slower variation of $t_{\rm osc}$.

The opposite gradients in Figure~\ref{fig:tosc-alphaA-alphaB} and Figure~\ref{fig:tosc-betaA-betaB} are mutually consistent consequences of the common dependence $v_i\propto\sqrt{-\alpha_i/\beta_i}$.  Increasing the magnitudes of the negative quadratic coefficients shortens the oscillation timescale, while increasing the quartic coefficients prolongs it. The two scans can also identify the parameter combinations that yield the same $t_{\rm osc}$. Such information is not available from a single benchmark point.

\begin{figure}[t] 
\centering
\includegraphics[scale=0.99,width=0.99\linewidth]{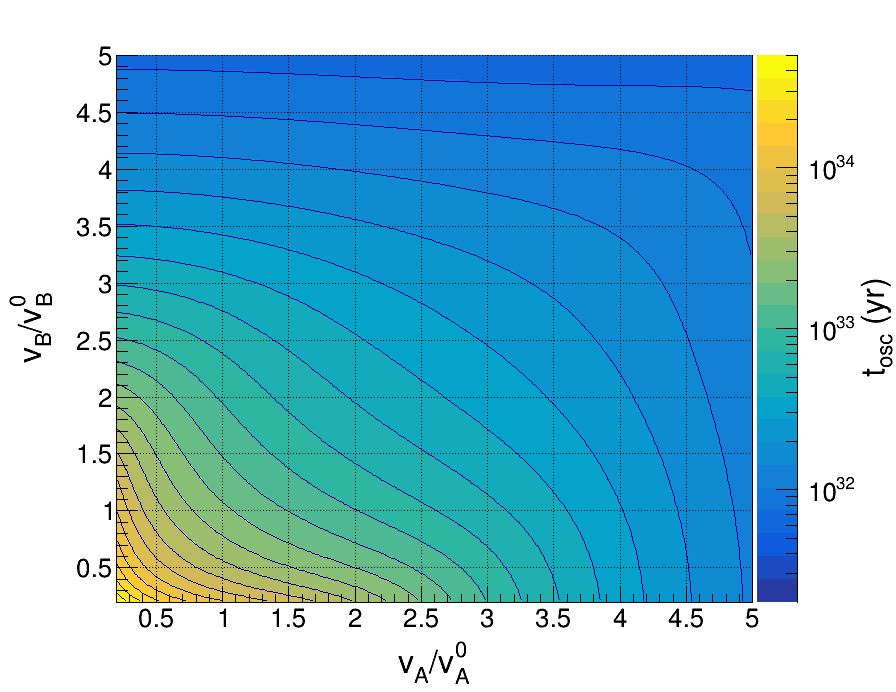}
\caption{Oscillation timescale $t_{\rm osc}$ as a function of the normalized condensate amplitudes $v_A/v_A^0$ and $v_B/v_B^0$. The logarithmic contours show a region with small condensate amplitudes and long oscillation timescales and a systematic reduction of $t_{\rm osc}$ as the Josephson mixing and integrated branch detuning increase.  (Color online)}
\label{fig:tosc_vA_vB}
\end{figure}

Figure~\ref{fig:tosc_vA_vB} presents the oscillation time as a function of the normalized condensate amplitudes $x=v_A/v_A^0$ and $y=v_B/v_B^0$. The longest oscillation times occur in the lower-left region, where both condensates are suppressed, reaching several times $10^{34}$ yr close to the lower scan boundary. At the reference point $x=y=1$, the model yields $t_{\rm osc} \sim 10^{33}$ yr, while  increasing either condensate amplitude decreases the oscillation timescale toward the order of $10^{31}$-$10^{32}$ yr.

This trend follows directly from Eq.~\eqref{eq:tosc}. As a result, greater condensate amplitudes enhance the coherent conversion matrix element, while the quartic variation of the integrated branch energies generally increases the detuning. Both effects lead to an increase in the two-level energy splitting and a decrease in $t_{\rm osc}$.  The curved contours in Figure~\ref{fig:tosc_vA_vB} reflect the competition between these two contributions, with a slight bending near the curve along which the branch contributions to the detuning cancel. Nevertheless the oscillation timescale remains finite along this trajectory, since the Josephson mixing keeps increasing with $v_A v_B$.

The small asymmetry between the two axes in Fig.~\ref{fig:tosc_vA_vB} arises from the unequal benchmark branch energies. In particular, the $B$-branch contribution to the detuning is larger than the corresponding $A$-branch contribution. The changes in the condensate amplitudes affect $t_{\rm osc}$ due to its dependence on the Josephson couplings and branch energies. We find long oscillation times over a wide range of parameters, not just at a special fine-tuned benchmark point.

\subsection{CP-sensitive asymmetries}

\begin{figure}[t] 
\centering
\includegraphics[scale=0.99,width=0.99\linewidth]{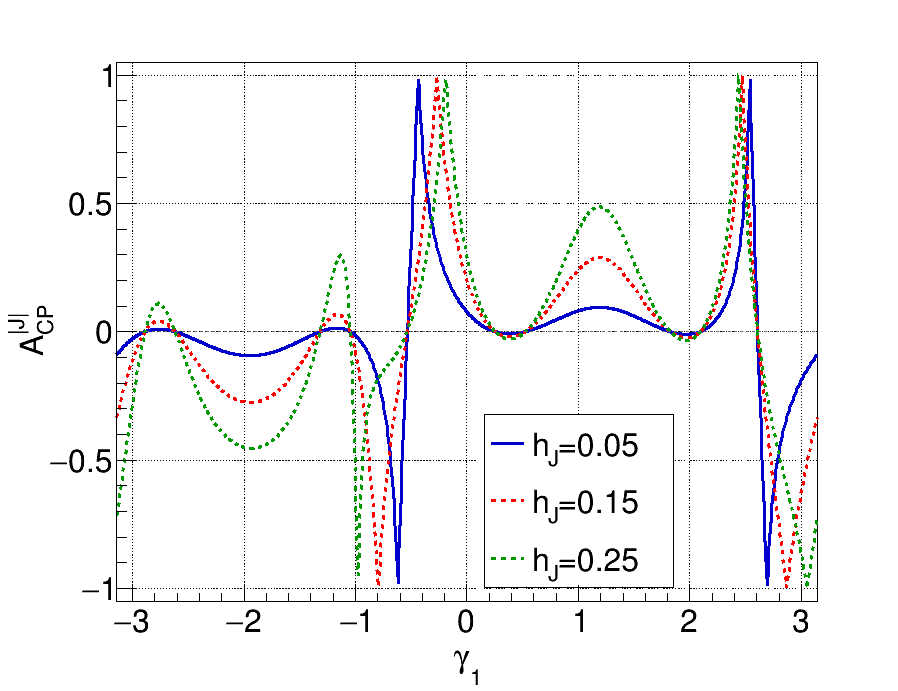}
\caption{CP-sensitive current-magnitude asymmetry $A_{CP}^{|J|}$ as a function of $\gamma_1$ for different values of $E_{J,2}/E_{J,1}$. Increasing the second-harmonic contribution modifies the interference pattern and shifts the extrema, where the asymmetry approaches $\pm 1$. (Color online)}
\label{fig:ACPabsJ-gamma1-I}
\end{figure}

\begin{figure}[t] 
\centering
\includegraphics[scale=0.99,width=0.99\linewidth]{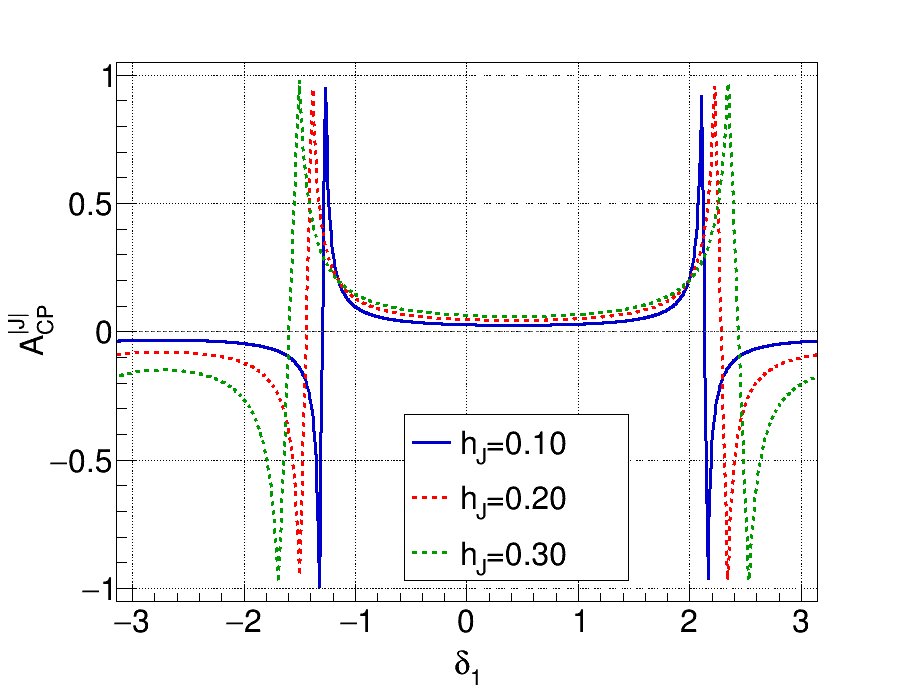}
\caption{CP-sensitive current-magnitude asymmetry $A_{CP}^{|J|}$ as a function of $\delta_1$ for several values of $E_{J,2}/E_{J,1}$. As the second-harmonic contribution increases, the central positive region widens, and the sharp features associated with zeros of the ordinary and CP-conjugate currents move farther apart. (Color online)}
\label{fig:ACPabsJ-delta1-I}
\end{figure}

\begin{figure}[t] 
\centering
\includegraphics[scale=0.99,width=0.99\linewidth]{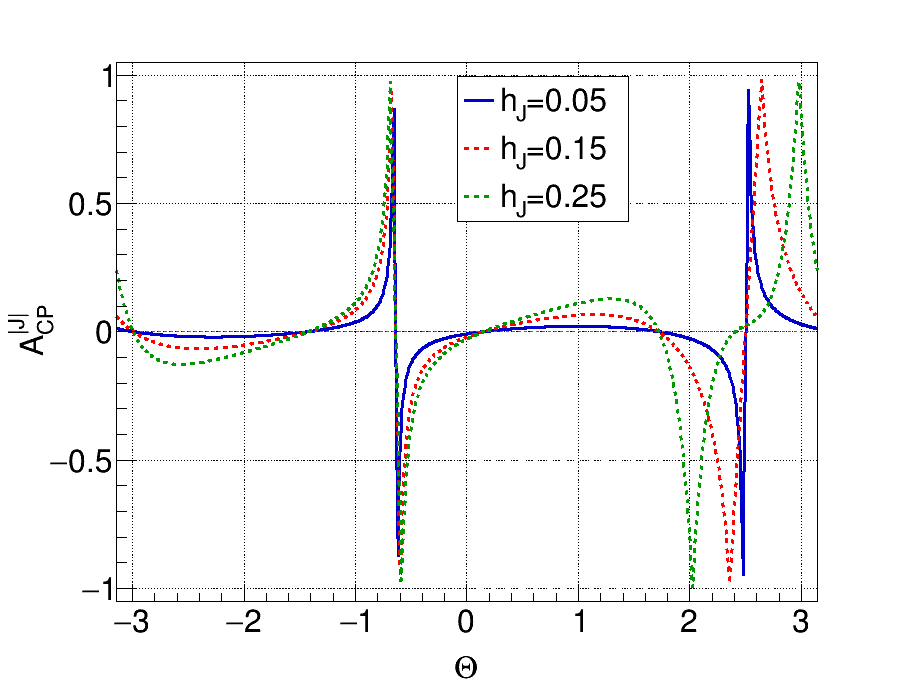}
\caption{CP-sensitive current-magnitude asymmetry $A_{CP}^{|J|}$ as a function of $\Theta$ for several values of $E_{J,2}/E_{J,1}$. Increasing the second-harmonic contribution shifts the positive and negative extrema farther apart and increases their magnitudes.  (Color online)}
\label{fig:ACPabsJ-theta-I}
\end{figure}

For Figs.~\ref{fig:ACPabsJ-gamma1-I}-\ref{fig:ACPabsJ-theta-I}, we use the current-level asymmetry defined in Eq.~\eqref{eq:ACP-J} with prescription I, which aligns the first harmonic of the ordinary and CP-conjugate currents. Therefore, the nonzero asymmetry shown in Figures~\ref{fig:ACPabsJ-gamma1-I}-\ref{fig:ACPabsJ-theta-I} is mainly due to the interference of the aligned first harmonic and the unaligned second harmonic. The remaining asymmetry thus arises from the two-harmonic structure even after the first harmonics have been aligned.

Figure~\ref{fig:ACPabsJ-gamma1-I} shows a strongly non-sinusoidal dependence of $A_{CP}^{|J|}$ on $\gamma_1$. We find several alternating positive and negative structures over a $2\pi$ interval, with narrow extrema approaching the physical bounds $A_{CP}^{|J|}=\pm1$. The phase dependence is more intricate because $\gamma_1$ enters the aligned first harmonic directly and the CP-conjugate second harmonic through $\zeta_I=-2\gamma_1$. The latter contains the phase combination $2\Theta+\delta_2+4\gamma_1-\gamma_2$. As $E_{J,2}/E_{J,1}$ increases, the magnitude of the asymmetry away from current zeros increases and the positions of sharp extrema shift, showing that a larger second-harmonic contribution enhances the CP-sensitive interference in this scan.

Figure~\ref{fig:ACPabsJ-delta1-I} displays a wider and more regular phase dependence. The asymmetry is relatively small and positive in the central $\delta_1$ region, but becomes negative in the outer regions with rapid transitions approaching $\pm1$ when either $J$ or $\bar{J}^{CP}$ passes through zero. As $E_{J,2}/E_{J,1}$ increases, the zero-current points become more separated, the central positive region becomes wider and the curves become more separated. This plot isolates the competition between a common first-harmonic contribution and different ordinary and CP-conjugate second-harmonic offsets because $\delta_1$ only shifts the common first-harmonic phase but does not directly affect the second-harmonic phases.

Figure~\ref{fig:ACPabsJ-theta-I} shows the response to the collective conversion phase $\Theta$. The presence of both first and second harmonic windings leads to extended regions of modest asymmetry separated by narrow sign-changing structures where the magnitude of one current becomes strongly suppressed. As $E_{J,2}/E_{J,1}$ increases, the asymmetry in the smooth regions increases and the positive and negative extrema are increasingly separated, especially for larger positive $\Theta$. The three scans in Figures~\ref{fig:ACPabsJ-gamma1-I}-\ref{fig:ACPabsJ-theta-I} show distinct dependences on$\gamma_1$, $\delta_1$ and $\Theta$. In each case, the $q_2=2$ contribution turns the relative phase mismatch into a nonzero current-magnitude asymmetry.

\begin{figure}[t] 
\centering
\includegraphics[scale=0.99,width=0.99\linewidth]{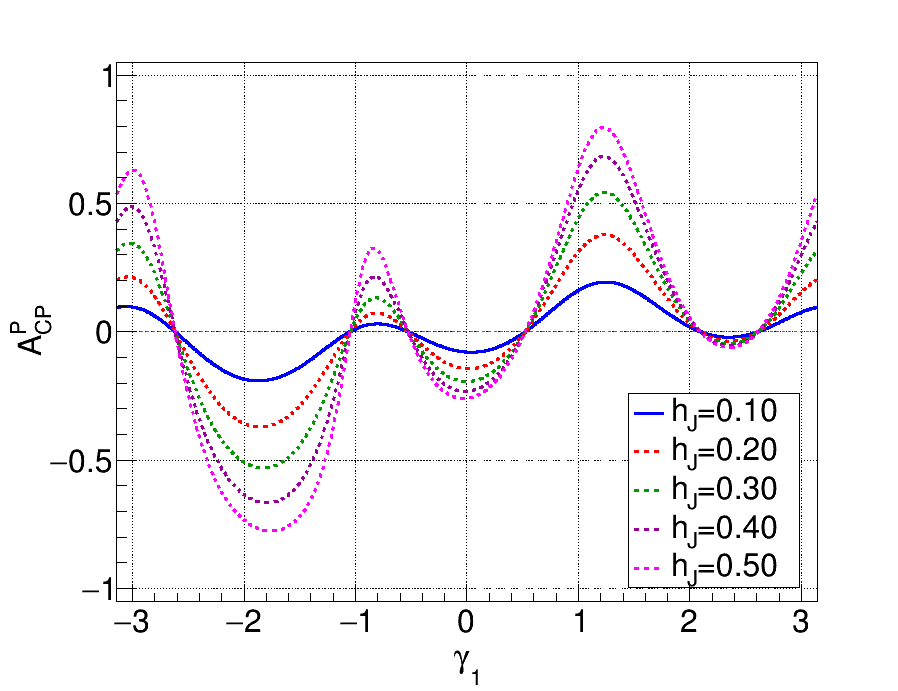}
\caption{Short-time CP-sensitive probability asymmetry $A_{CP}^{P}$ as a function of $\gamma_1$ for several values of $E_{J,2}/E_{J,1}$. Increasing the second-harmonic contribution enhances the positive and negative asymmetry peaks, while the principal nodes remain nearly unchanged. (Color online)}
\label{fig:ACPPI_gamma1}
\end{figure}

\begin{figure}[t] 
\centering
\includegraphics[scale=0.99,width=0.99\linewidth]{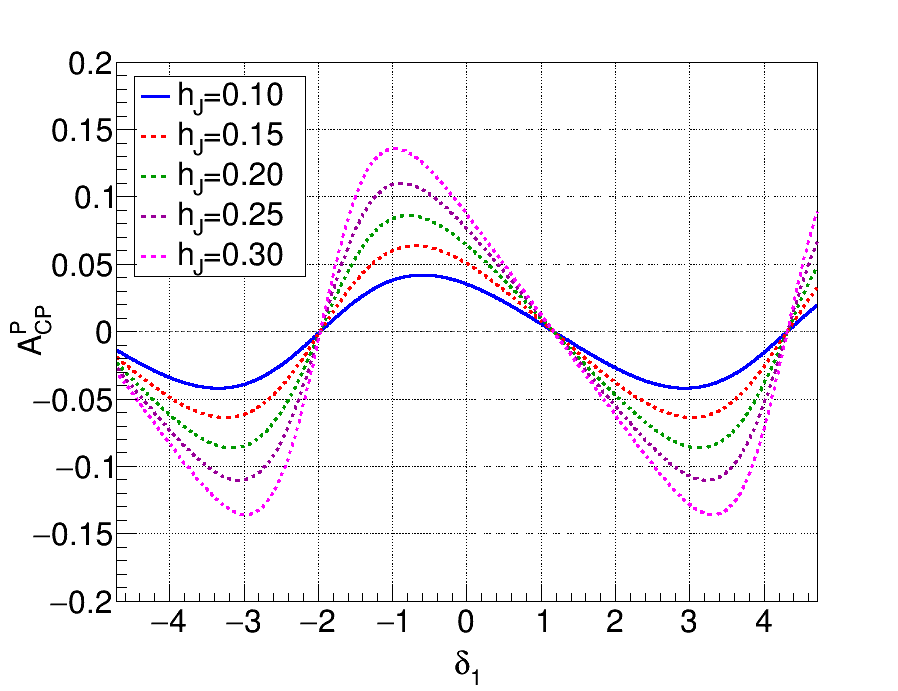}
\caption{Short-time CP-sensitive probability asymmetry $A_{CP}^{P}$ as a function of $\delta_1$ for several values of $E_{J,2}/E_{J,1}$. Increasing the second-harmonic contribution enhances the asymmetry while leaving the zero crossings nearly unchanged. (Color online)}
\label{fig:ACPPI_delta1}
\end{figure}

\begin{figure}[t] 
\centering
\includegraphics[scale=0.99,width=0.99\linewidth]{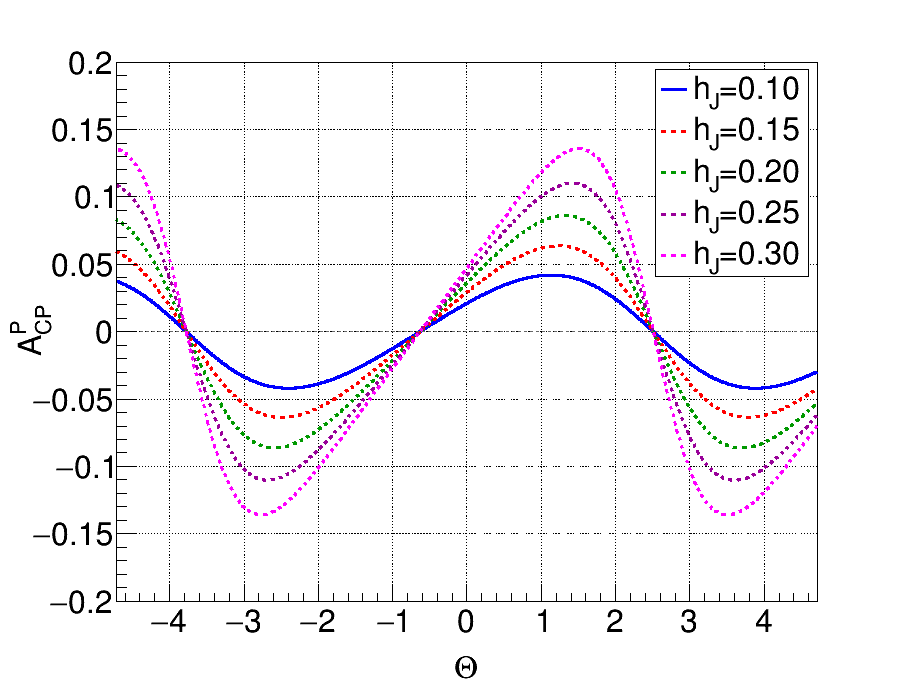}
\caption{Short-time CP-sensitive probability asymmetry $A_{CP}^{P}$ as a function of $\Theta$ for several values of $E_{J,2}/E_{J,1}$. Increasing the second-harmonic contribution enhances the asymmetry while leaving the zero crossings nearly unchanged. (Color online)}
\label{fig:ACPPI_theta}
\end{figure}

The short-time probability asymmetry in Figs.~\ref{fig:ACPPI_gamma1}-\ref{fig:ACPPI_theta} is obtained by  evaluating Eq.~\eqref{eq:ACP-P-short}. At leading order in the short-time expansion, the common time dependence cancels and the asymmetry has no explicit dependence on the diagonal detuning. Therefore, the scans compare the CP-sensitive interference in the projected conversion matrix elements directly. The first harmonic is aligned between the ordinary and CP-conjugate channels, so the non-zero asymmetry isolates the relative-phase mismatch induced by coherent interference with the second harmonic.

Figure~\ref{fig:ACPPI_gamma1} shows that the dependence on the first-harmonic CP-even channel phase $\gamma_1$ is periodic, sign-changing, and considerably more structured than the dependences on the other scanned phases. Increasing the harmonic ratio $E_{J,2}/E_{J,1}$ from $0.10$ to $0.50$ substantially enhances the magnitudes of both the positive and negative extrema, while leaving the principal zero crossings nearly unchanged. The common nodes are identified with phase configurations where $|M_{\rm eff}|=|\bar{M}_{\rm eff}|$ and the rapidly increasing peak magnitudes indicate that the second harmonic enhances the CP-sensitive probability asymmetry. The multiple alternating extrema arise because the coefficient of $\gamma_1$ is different in the ordinary and CP-conjugate second-harmonic interference phases.

Figure~\ref{fig:ACPPI_delta1} shows that the dependence on the CP-odd phase $\delta_1$ is smoother and roughly sinusoidal. All curves exhibit nearly identical zero crossings, while their maximum absolute amplitudes increase monotonically as $E_{J,2}/E_{J,1}$ rises from $0.10$ to $0.30$. Increasing the harmonic ratio changes the asymmetry magnitude while leaving the zero crossings nearly unchanged over the displayed range. In this scan, the sign of the short-time probability asymmetry is determined by the value of $\delta_1$, while the magnitude of the asymmetry grows with the strength of the second-harmonic contribution throughout the parameter range depicted.

Figure~\ref{fig:ACPPI_theta} shows the corresponding dependence on the macroscopic relative phase $\Theta$. The curves exhibit essentially the same amplitude hierarchy as those in Figure~\ref{fig:ACPPI_delta1}, but their oscillatory pattern is shifted along the horizontal axis, with nearly identical zero crossings. The asymmetry remains positive over a broad intermediate region, reaches its maximum within this region, and becomes negative toward the boundaries of the displayed interval. Figures~\ref{fig:ACPPI_delta1} and \ref{fig:ACPPI_theta} show similar behavior because $\delta_1$ and $\Theta$ enter the relevant interference phase in the same form, apart from different offsets. By contrast, varying $\gamma_1$ changes the interference pattern more substantially.

Figures~\ref{fig:ACPPI_gamma1}, \ref{fig:ACPPI_delta1}, and \ref{fig:ACPPI_theta} show that the $\gamma_1$ scan has the largest asymmetry and most complicated phase dependence, whereas the $\delta_1$ and $\Theta$ scans have similar envelopes related by a phase shift. In all cases, as $E_{J,2}/E_{J,1}$ increases, the magnitude of the asymmetry increases without moving the zeros of the asymmetry significantly. Within the parameter range shown, the harmonic ratio mainly controls the asymmetry magnitude, whereas the phase parameters determine its sign and nodal structure. The asymmetry vanishes in the single-harmonic limit. This indicates that the short-time difference between the ordinary and CP-conjugate collective branch-transition probabilities originates from interference between the projected first- and second-harmonic Josephson channels rather than from either channel separately.

\subsection{Josephson and baryon-number currents}

\begin{figure}[t] 
\centering
\includegraphics[scale=0.99,width=0.99\linewidth]{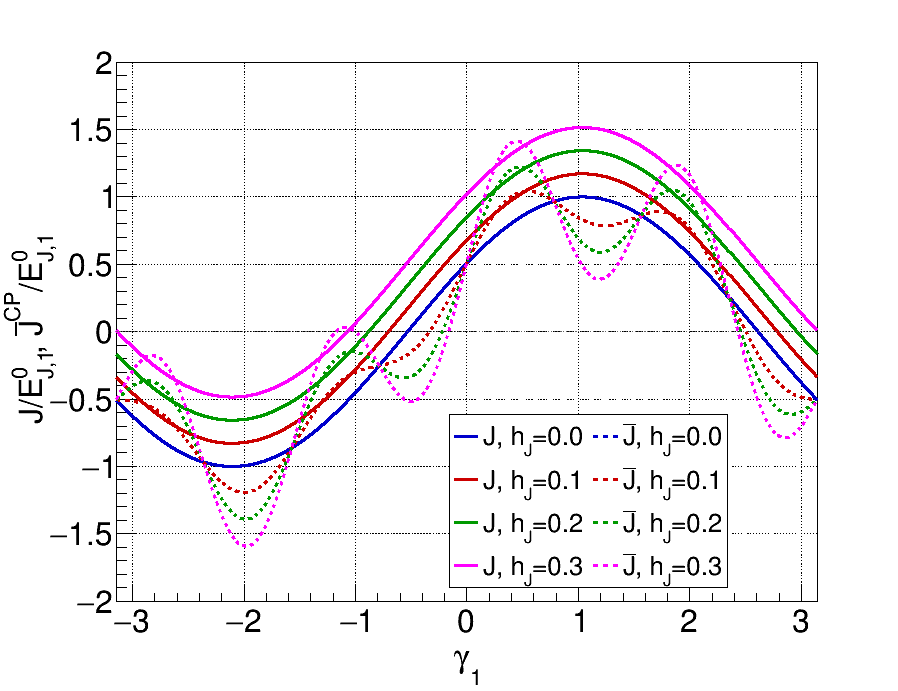}
\caption{Normalized ordinary and CP-conjugate currents as functions of $\gamma_1$ for several values of $h_J$. The CP-conjugate current varies more rapidly with $\gamma_1$ because the second-harmonic phase contains a $4\gamma_1$ term. (Color online)}
\label{fig:J_Jbar_gamma1_I}
\end{figure}

\begin{figure}[t] 
\centering
\includegraphics[scale=0.99,width=0.99\linewidth]{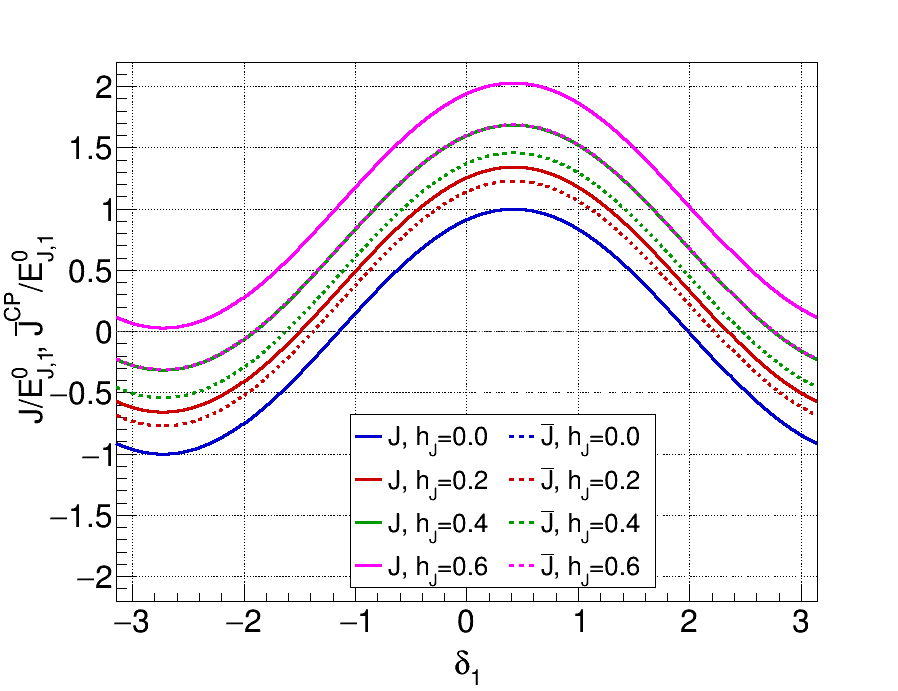}
\caption{Normalized ordinary current $J/E_{J,1}^{0}$ and CP-conjugate current $\bar J^{CP}/E_{J,1}^{0}$ as functions of $\delta_1$ for several second-harmonic ratios $h_J$. Increasing $h_J$ produces a growing offset and separation while preserving the common sinusoidal dependence. (Color online)}
\label{fig:J_Jbar_delta1_I}
\end{figure}

\begin{figure}[t] 
\centering
\includegraphics[scale=0.99,width=0.99\linewidth]{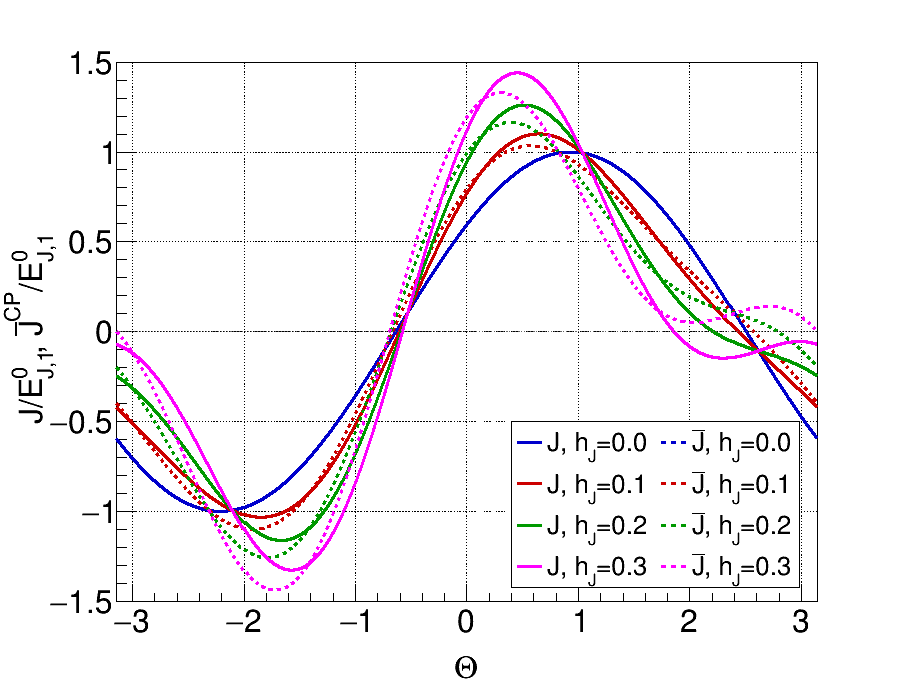}
\caption{Normalized ordinary and CP-conjugate currents, $J/E_{J,1}^{0}$ and $\bar J^{CP}/E_{J,1}^{0}$, as functions of $\Theta$ for several values of $h_J$. Increasing $h_J$ enhances the second-harmonic distortion and changes the separation between the curves. (Color online)}
\label{fig:J_Jbar_Theta_I}
\end{figure}

The normalized ordinary and CP-conjugate Josephson currents shown in Figs.~\ref{fig:J_Jbar_gamma1_I}-\ref{fig:J_Jbar_Theta_I} are obtained from Eqs.~\eqref{eq:J}, and \eqref{eq:JCP}. Since $E_{J,1}=E_{J,1}^{0}$ is fixed in these scans, the plotted ratio $h_J=E_{J,2}/E_{J,1}^{0}$ coincides with the harmonic ratio defined in Eq.~\eqref{eq:rJ}. The first harmonic is perfectly aligned between $J$ and $\bar J^{CP}$ and thus their difference isolates the contribution associated with the second-harmonic phase structure.

Figure~\ref{fig:J_Jbar_gamma1_I} shows a more intricate dependence on the CP-even channel phase $\gamma_1$ than the corresponding $\delta_1$ and $\Theta$ scans. The ordinary current has a smooth single-harmonic shape with an offset depending on $h_J$, whereas $\bar J^{CP}$ develops additional maxima, minima, and zero crossings as $h_J$ increases. The more intricate current-phase dependence arises from the ($4\gamma_1$) term in the CP-conjugate second-harmonic phase. This additional phase dependence modifies the interference between the two harmonics. Therefore, the second harmonic affects both the current magnitude and its dependence on $\gamma_{1}$.

Figure~\ref{fig:J_Jbar_delta1_I} shows a common sinusoidal dependence on the CP-odd phase $\delta_1$. The curves move up and down with increasing $h_J$, but their amplitude and the positions of the extrema are not affected, since in this scan the second harmonic terms do not depend on $\delta_1$. The ordinary and CP-conjugate currents coincide at $h_J=0$, while their nearly constant separation increases with increasing $h_J$, indicating that the current difference is generated by the second harmonic channel, not the aligned first harmonic channel. The increasing offset also affects the phase intervals in which the current reverses, suggesting that the second harmonic can change the phase intervals in which the collective conversion current is positive or negative.

Figure~\ref{fig:J_Jbar_Theta_I} shows the explicit dependence on the macroscopic relative phase $\Theta$. At $h_J=0$, the ordinary and CP-conjugate currents coincide and vary sinusoidally with $\Theta$. A nonzero second harmonic shifts the extrema, distorts the positive and negative lobes, and increases the separation between $J$ and $\bar J^{\mathrm{CP}}$. The displaced extrema and additional secondary features are due to interference between the $\Theta$ and $2\Theta$ harmonics and demonstrate phase-controlled enhancement, suppression and reversal of the coherent pair-transfer current. Figures~\ref{fig:J_Jbar_delta1_I}-\ref{fig:J_Jbar_Theta_I} show how the phase dependence of the two conversion channels enters the ordinary and CP-conjugate Josephson currents within the present model. The Josephson currents reflect the coherent mixing between the collective branches dominated by neutron scalar pairing and antineutron tensor pairing.

\begin{figure}[t] 
\centering
\includegraphics[scale=0.99,width=0.99\linewidth]{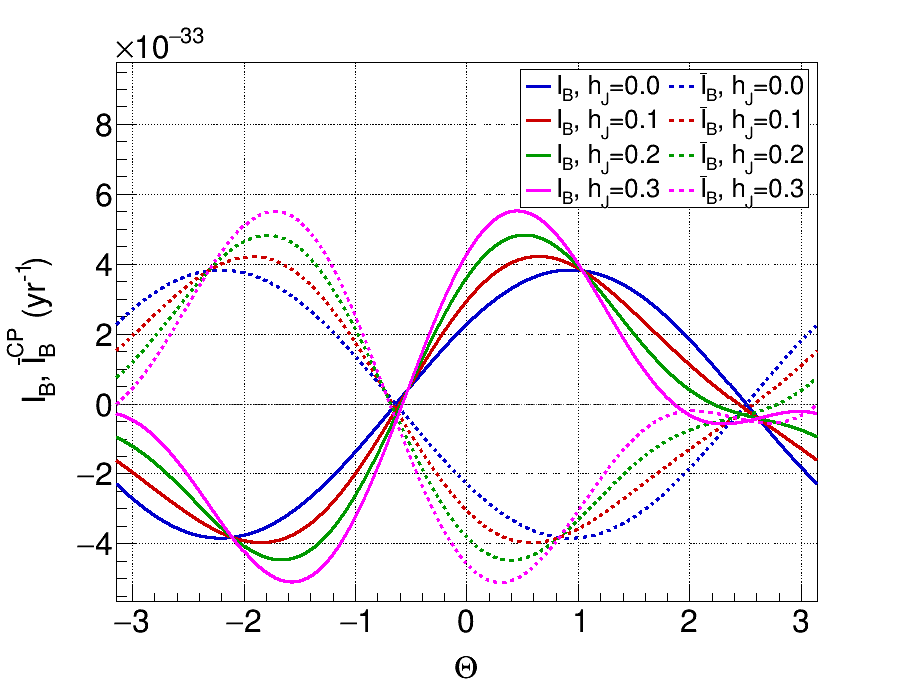}
\caption{Baryon-number Josephson currents $I_B$ (solid lines) and $\bar I_B^{CP}$ (dashed lines) as functions of $\Theta$ for $h_J=0$, $0.1$, $0.2$, and $0.3$. Increasing $h_J$ introduces larger deviations from sinusoidal behavior, with different phase dependences for the ordinary and CP-conjugate currents. (Color online)}
\label{fig:IB_IbarB_Theta}
\end{figure}

\begin{figure}[t] 
\centering
\includegraphics[scale=0.99,width=0.99\linewidth]{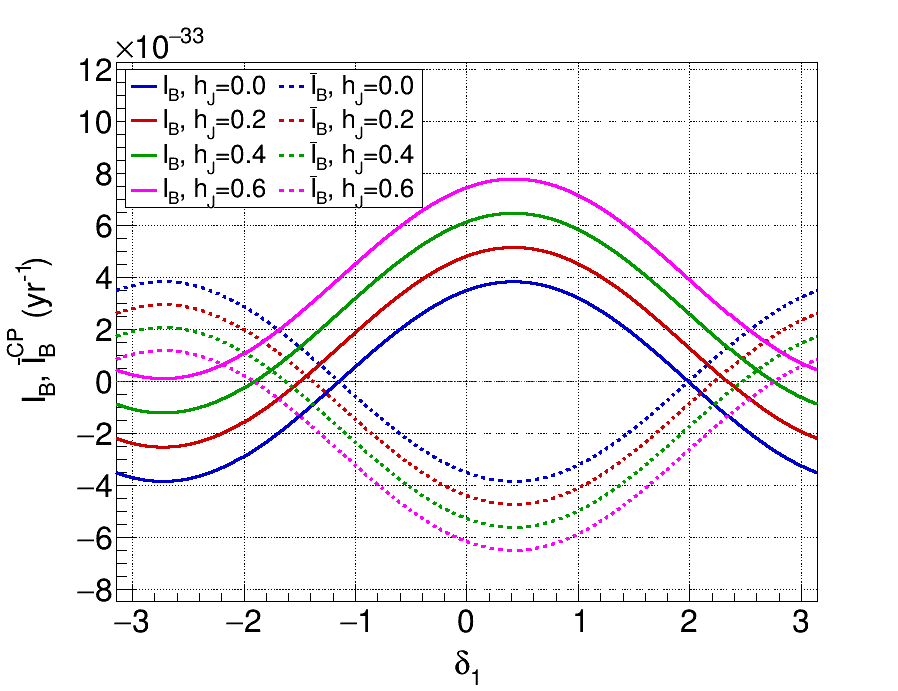}
\caption{Baryon-number Josephson currents $I_B$ (solid lines) and $\bar I_B^{CP}$ (dashed lines) as functions of $\delta_1$ for $h_J=0$, $0.2$, $0.4$, and $0.6$. Increasing $h_J$ shifts the current profiles, displacing their zero crossings and increasing the separation between the ordinary and CP-conjugate currents. (Color online)}
\label{fig:IB_IbarB_delta1}
\end{figure}

\begin{figure}[t] 
\centering
\includegraphics[scale=0.99,width=0.99\linewidth]{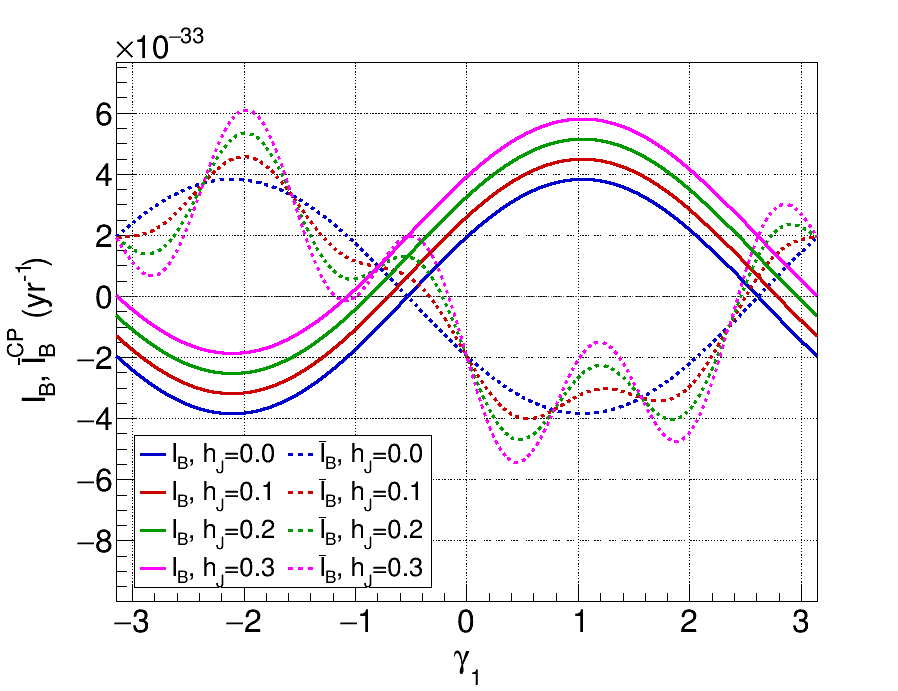}
\caption{Baryon-number Josephson currents $I_B$ (solid lines) and $\bar I_B^{CP}$ (dashed lines) as functions of $\gamma_1$ for $h_J=0$, $0.1$, $0.2$, and $0.3$. As $h_J$ increases, the $4\gamma_1$ term in the CP-conjugate second-harmonic phase produces more pronounced variations in $\bar I_B^{CP}$. (Color online)}
\label{fig:IB_IbarB_gamma1}
\end{figure}

Figs.~\ref{fig:IB_IbarB_Theta}-\ref{fig:IB_IbarB_gamma1} show the baryon-number Josephson currents obtained using the ordinary and CP-conjugate transfer assignments defined above.
Since the factors $q_n$ already enter the Josephson currents, these transfer assignments are already taken into account by the factors $q_n$ and thus no extra multiplicity factor is needed. The first harmonic is aligned between the ordinary and CP-conjugate phase currents, while the second harmonic contains different phase combinations and generates the remaining difference between the prescribed baryon-number currents.

Figure~\ref{fig:IB_IbarB_Theta} shows $I_B$ and $\bar I_B^{CP}$ as functions of the dynamical phase $\Theta$ for $h_J=0$, $0.1$, $0.2$, and $0.3$. At $h_J=0$, both currents reduce to single-harmonic sinusoids with equal magnitudes and opposite signs. As $h_J$ increases, the second harmonic progressively distorts the sinusoidal profiles, shifts the extrema and zero crossings, and enhances the maximum current magnitude while keeping it of order $10^{-33}\ {\rm yr}^{-1}$. Since second-harmonic phases are different, the ordinary and CP-conjugate curves are distorted differently. This reveals that $\Theta$ controls not only the current through the harmonic phases but also the interference between the first- and second-harmonic conversion channels. Therefore, the second harmonic produces a phase-dependent difference between the ordinary and CP-conjugate baryon-number currents.

Figure~\ref{fig:IB_IbarB_delta1} shows the dependence on the CP-odd phase $\delta_1$ for $h_J=0$, $0.2$, $0.4$ and $0.6$. Since $\delta_1$ appears in the first but not the second harmonic, increasing $h_J$ leaves the fundamental sinusoidal dependence on $\delta_1$ essentially unchanged, but gives systematic vertical displacements of the curves. The ordinary-current curves move mostly up, while the CP-conjugate-current curves move down, so that their zero crossings shift and their separation increases. At $h_J=0.6$ the ordinary and CP-conjugate currents are of order  $+ 10^{-33}\ {\rm yr}^{-1}$ and $- 10^{-33}\ {\rm yr}^{-1}$, respectively. Figure~\ref{fig:IB_IbarB_delta1} therefore distinguishes the phase modulation induced by the first harmonic from the offset introduced by the second harmonic, illustrating how the CP-odd coupling phase and its interplay with the second harmonic determine the baryon-number current.

Figure~\ref{fig:IB_IbarB_gamma1} shows the currents as a function of the CP-even channel phase $\gamma_1$ for the values of $h_J=0$, $0.1$, $0.2$ and $0.3$. For the ordinary current, $\gamma_1$ enters into the first harmonic while the second harmonic phase does not depend on $\gamma_1$. Increasing $h_J$ mainly shifts the smooth single-period sinusoidal ordinary-current curves. The behavior of the CP-conjugate current is very different, since its second-harmonic phase contains $4\gamma_1$. Thus a nonzero $h_J$ leads to a more rapidly varying contribution to $\bar I_B^{CP}$, additional extrema, larger distortions, and a more pronounced deviation from the simple sign-reversed behavior found at $h_J=0$. Among the three cases, Figure~\ref{fig:IB_IbarB_gamma1} shows the strongest dependence on the CP-even phase $\gamma_1$. This behavior results from the two-harmonic interference under the adopted CP-conjugate phase mapping. Figure~\ref{fig:IB_IbarB_gamma1} shows that, under the adopted CP-conjugate phase mapping, the interference between the two harmonics produces a stronger dependence of the baryon-number currents on the CP-even phase $\gamma_1$.

Figures~\ref{fig:IB_IbarB_Theta}-\ref{fig:IB_IbarB_gamma1} show three complementary phase dependences of the same coherent response. The comparison also shows that the first harmonic alone produces only the sign reversal associated with the opposite ordinary and CP-conjugate transfer assignments, whereas the second harmonic generates the nontrivial shape and phase differences between the two processes. The baryon-number currents express the multi-harmonic coherent dynamics in terms of charge-transfer rates. It thereby connects the channel phase structure of the effective interaction to macroscopic, CP-sensitive baryon-number currents.

\begin{figure}[t] 
\centering
\includegraphics[scale=0.99,width=0.99\linewidth]{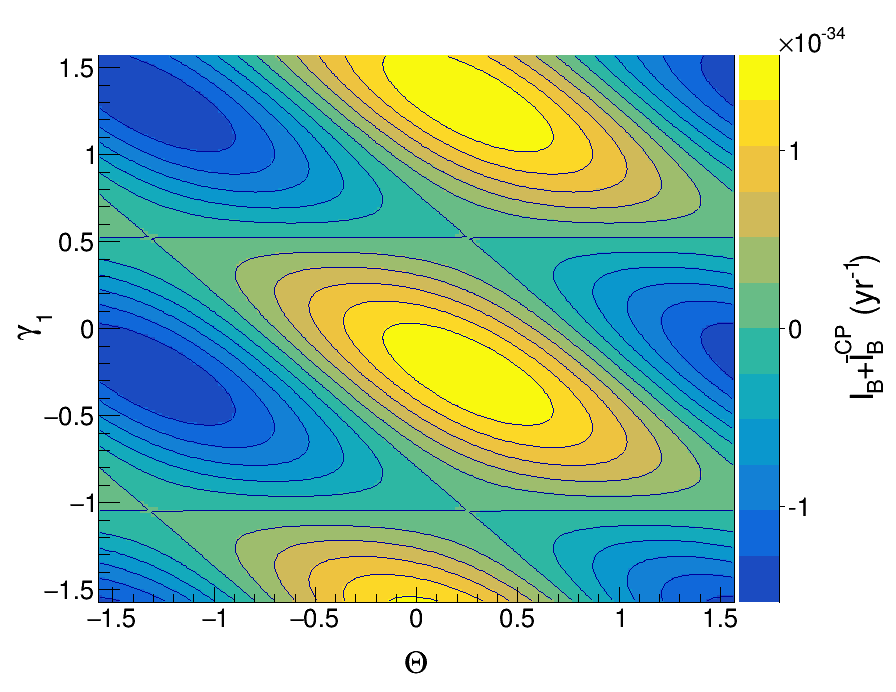}
\caption{CP-sensitive residual baryon-number transfer rate $I_B+\bar I_B^{CP}$ in the $(\Theta,\gamma_1)$ plane, showing alternating regions of positive and negative residual current, separated by nodal lines. (Color online)}
\label{fig:netB_theta_gamma1}
\end{figure}

\begin{figure}[t] 
\centering
\includegraphics[scale=0.99,width=0.99\linewidth]{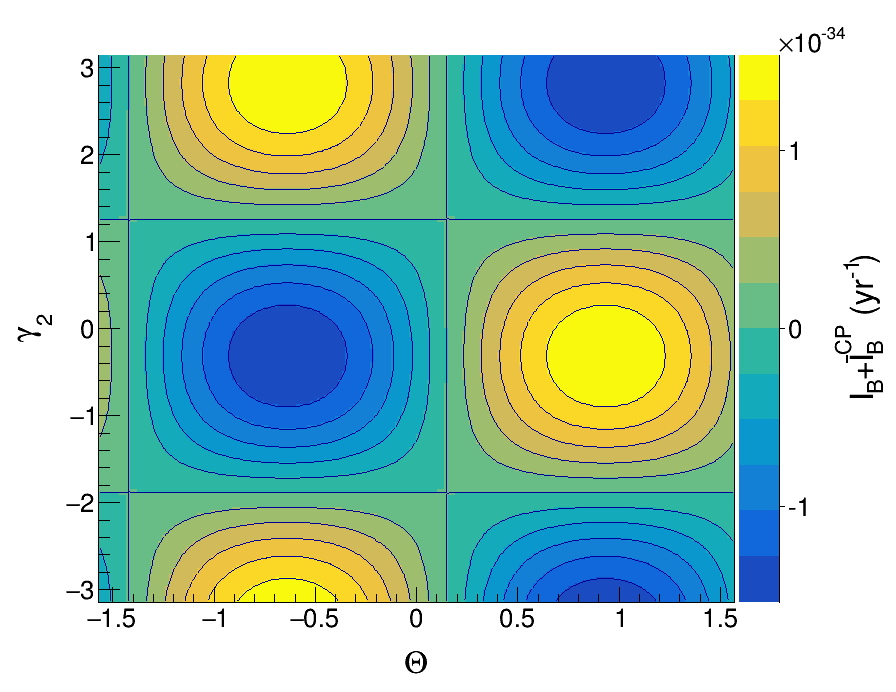}
\caption{CP-sensitive residual baryon-number transfer rate $I_B+\bar I_B^{CP}$ as a function of $\Theta$ and $\gamma_2$. The rate alternates in sign across the $(\Theta,\gamma_2)$ plane. (Color online)}
\label{fig:netB_theta_gamma2}
\end{figure}

\begin{figure}[t] 
\centering
\includegraphics[scale=0.99,width=0.99\linewidth]{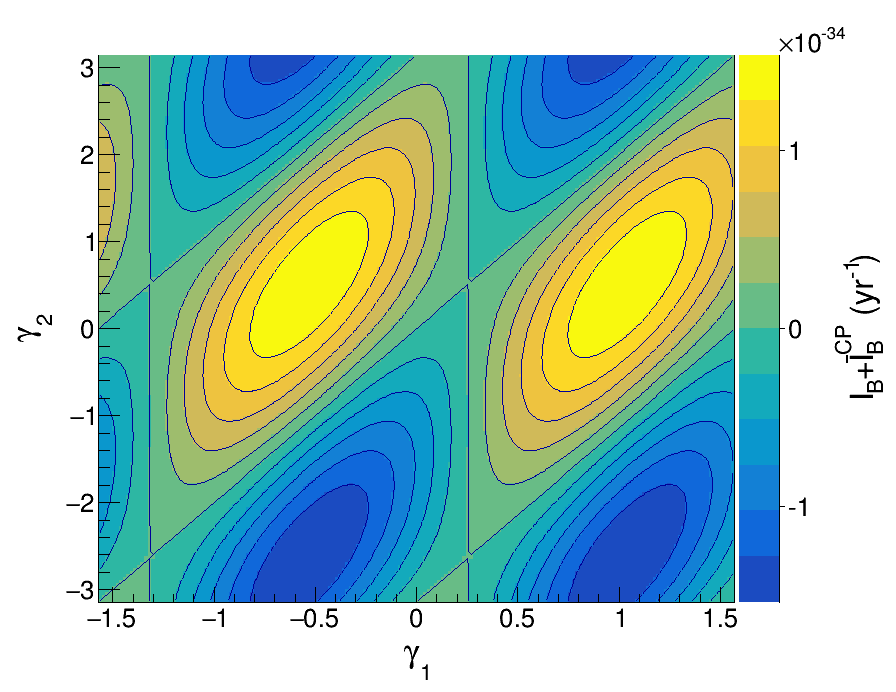}
\caption{CP-sensitive residual baryon-number transfer rate $I_B+\bar I_B^{CP}$ as a function of $\gamma_1$ and $\gamma_2$. The phase-dependent bands show regions of positive and negative residual current, separated by lines along which the ordinary and CP-conjugate currents cancel. (Color online)}
\label{fig:netB_gamma1_gamma2}
\end{figure}

For the adopted phase-alignment prescription, the sum $I_B+\bar I_B^{CP}$ compares the ordinary and CP-conjugate baryon-number currents. The two processes involve elementary baryon-number transfers of opposite signs.
Since $\Delta\bar B_0=-\Delta B_0$, this sum is proportional to the difference between the corresponding Josephson phase currents, $I_B+\bar I_B^{CP}=4 \left(J-\bar J^{CP}\right)/\hbar$. 
The contributions of the first-harmonic terms cancel exactly, yielding 
\begin{equation}
I_B+\bar{I}_{B}^{CP}
=
\frac{16E_{J,2}}{\hbar}
\cos(2\Theta+\delta_2+2\gamma_1)
\sin(\gamma_2-2\gamma_1).
\label{IBcp}
\end{equation}
Equation~(\ref{IBcp}) depends on both the relative CP-even channel phase and the initial collective condensate phase $\Theta$. The residual current can remain nonzero even when the CP-odd coupling phases vanish, and its dependence on the initial condensate phase does not establish spontaneous CP violation. We therefore refer to it as the CP-sensitive residual baryon-number transfer rate. Under the adopted phase-alignment prescription, this quantity measures the residual difference between the ordinary and CP-conjugate baryon-number currents, evaluated with the same current normalization. A vanishing value indicates exact cancellation of the two CP-related flows, while a positive or negative value indicates the direction of the residual imbalance. The residual current does not necessarily represent the net baryon-number production rate of a physical condensate. Such an interpretation requires an ensemble model specifying the populations and statistical weights of the ordinary and CP-conjugate initial sectors.

Figure~\ref{fig:netB_theta_gamma1} shows the combined dependence on $\Theta$ and $\gamma_1$. The distribution shows alternating positive and negative lobes, separated by diagonal and roughly horizontal zero-rate lines. Varying $\gamma_1$ changes both the oscillatory phase and the amplitude of the residual current, giving rise to the tilted and distorted contours. The roughly horizontal nodes satisfy $\sin(\gamma_2-2\gamma_1)=0$. For the benchmark value $\gamma_2=\pi/3$, the residual current vanishes at $\gamma_1=\pi/6$ and $\gamma_1=-\pi/3$ within the displayed interval. Figure~\ref{fig:netB_theta_gamma1} shows that the two baryon-number currents can cancel exactly at certain phase configurations, even when the effective conversion amplitudes remain sizable.

Figure~\ref{fig:netB_theta_gamma2} shows the combined dependence on $\Theta$ and $\gamma_2$. With $\gamma_1$ fixed, the cosine and sine factors in Eq.~\eqref{IBcp} determine the $\Theta$ and $\gamma_2$ dependences, respectively, giving rise to horizontal and vertical nodal lines. The residual current changes sign across the nodal lines and reaches its largest magnitude near the centers of the alternating positive and negative regions. Therefore, this figure shows that the condensate phase controls the oscillatory factor, while the relative CP-even phase controls the sign and amplitude of the residual current.

Figure~\ref{fig:netB_gamma1_gamma2} shows the correlation between the two CP-even channel phases. In contrast to Figure~\ref{fig:netB_theta_gamma2}, the contours form tilted, elongated lobes because $\gamma_1$ affects both the oscillatory factor and the relative phase $\gamma_2-2\gamma_1$. The diagonal zero rate trajectories correspond to integer multiples of $\pi$ in $\gamma_2-2\gamma_1$. The other set of almost vertical nodes comes from the cosine factor. Figure~\ref{fig:netB_gamma1_gamma2} shows the phase combinations for which the residual baryon-number current vanishes, as well as the neighboring regions where it changes sign. These features reflect the interference between the conversion channels.

Figures~\ref{fig:netB_theta_gamma1}-\ref{fig:netB_gamma1_gamma2} show various aspects of the CP-sensitive residual baryon-number transfer due to the mismatch between the ordinary and CP-conjugate coherent responses. The positive and negative regions correspond to opposite signs of this residual imbalance, while the nodal manifolds correspond to phase configurations where the two CP-related baryon-number flows cancel exactly. These figures show the dependence of the residual current on the phase parameters, rather than the net baryon-number production rate of a single physical system. If the two currents correspond to distinct physical subensembles, the mean baryon-number transfer rate is their population-weighted average. For equal populations, it reduces to $ \bigl(I_B+\bar{I}_{B}^{CP}\bigr)/2$.

\begin{figure}[t] 
\centering
\includegraphics[scale=0.99,width=0.99\linewidth]{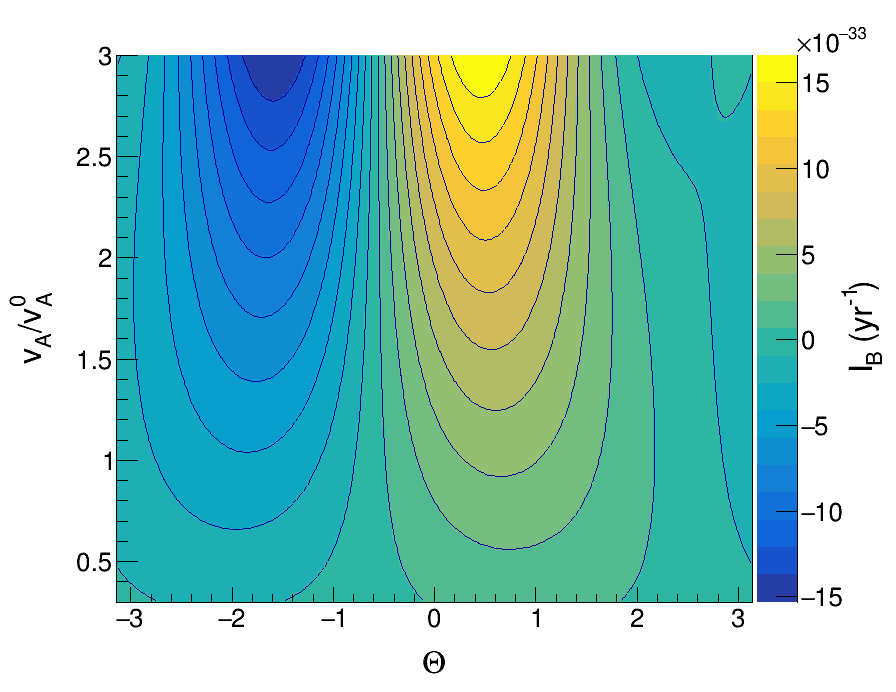}
\caption{Baryon-number Josephson current $I_B$ as a function of $\Theta$ and $v_A/v_A^{0}$ for $h_{J}=E_{J,2}^{0}/E_{J,1}^{0}=0.1$. The current amplitude increases with $v_A$, while its phase dependence remains dominated by the first harmonic. (Color online)}
\label{fig:IB_theta_rA_rh01}
\end{figure}

\begin{figure}[t] 
\centering
\includegraphics[scale=0.99,width=0.99\linewidth]{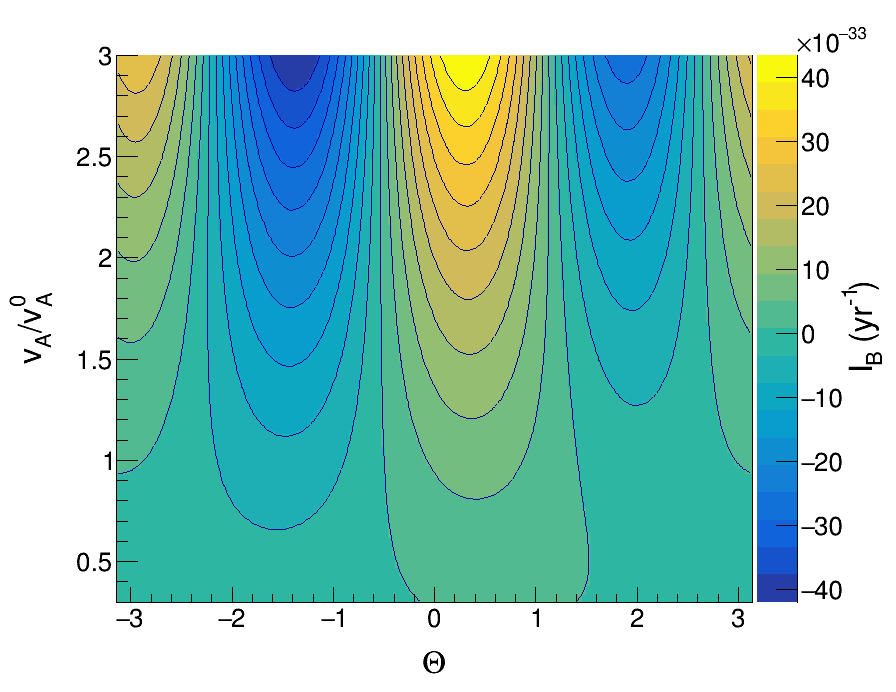}
\caption{Baryon-number Josephson current $I_B$ as a function of $\Theta$ and $v_A/v_A^{0}$ for $h_{J}=0.5$. The larger second-harmonic contribution increases the current amplitude and produces greater deviations from sinusoidal phase dependence. (Color online)}
\label{fig:IB_theta_rA_rh05}
\end{figure}

\begin{figure}[t] 
\centering
\includegraphics[scale=0.99,width=0.99\linewidth]{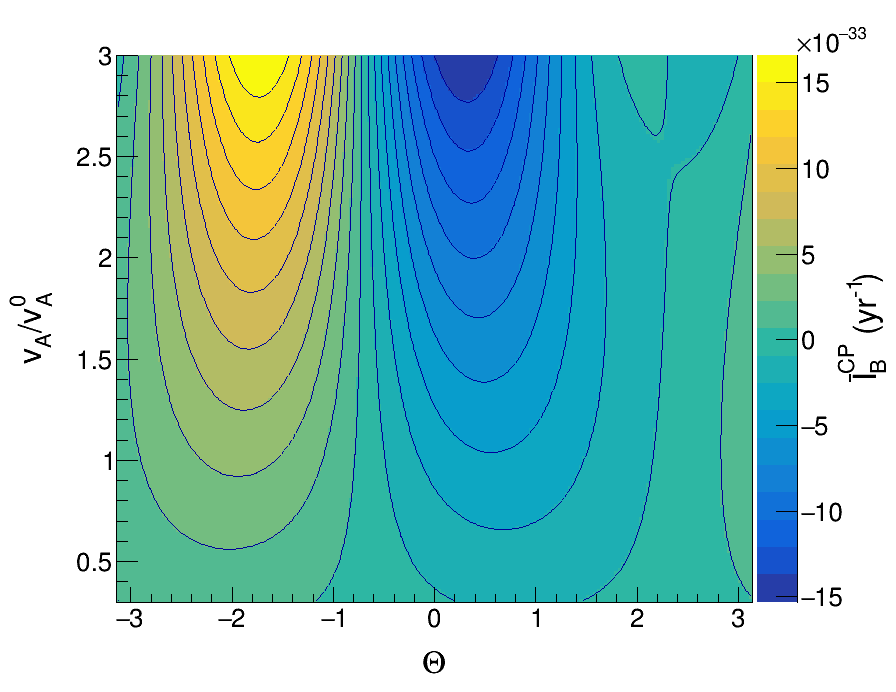}
\caption{CP-conjugate baryon-number Josephson current $\bar I_B^{CP}$ as a function of $\Theta$ and $v_A/v_A^{0}$ for $h_{J}=0.1$. Compared with the ordinary current, the CP-conjugate current exhibits a shifted phase dependence. (Color online)}
\label{fig:IbarB_I_theta_rA_rh01}
\end{figure}

\begin{figure}[t] 
\centering
\includegraphics[scale=0.99,width=0.99\linewidth]{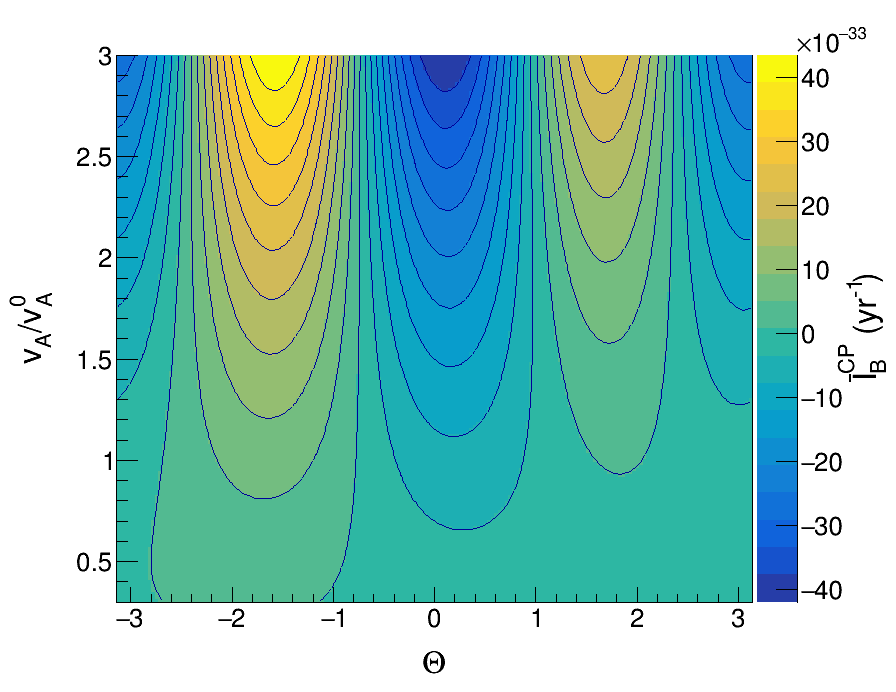}
\caption{CP-conjugate baryon-number Josephson current $\bar I_B^{CP}$ as a function of $\Theta$ and $v_A/v_A^{0}$ for $h_{J}=0.5$. The larger second-harmonic contribution increases the current amplitude and shifts its phase dependence relative to the ordinary current. (Color online)}
\label{fig:IbarB_I_theta_rA_rh05}
\end{figure}

The baryon-number Josephson current $I_B$ describes the change in the baryon-number expectation value due to coherent conversion between the two collective condensate branches. In the present application, its first- and second-harmonic components correspond to elementary and double-conversion contributions, respectively. The current thus directly measures the transfer of baryon number at the effective level, but should not be regarded as the rate of a single, uniquely defined, microscopic $nn\rightarrow\bar n\bar n$ event if both harmonics are present.

Figure~\ref{fig:IB_theta_rA_rh01} shows the baryon-number current $I_B$ for $h_{J}=0.1$. At small $v_A/v_A^{0}$, the current is weak. Its positive and negative extrema grow rapidly as the condensate amplitude increases. The first harmonic largely determines the alternating pattern along $\Theta$, while the second harmonic becomes more pronounced at larger $v_A/v_A^0$, causing the contour lines to bend. Near the upper end of the scanned range, the current reaches the order of $10^{-32}$ yr$^{-1}$. Its increasing magnitude reflects the growth of the condensate amplitude, with the second-harmonic contribution becoming more pronounced despite its smaller benchmark strength.

Figure~\ref{fig:IB_theta_rA_rh05} shows the baryon-number current for $h_{J}=0.5$.
Compared with Figure~\ref{fig:IB_theta_rA_rh01}, the current extrema increase by a factor of a few near $v_A/v_A^0=3.0$. The phase dependence also develops additional alternating lobes and more strongly curved contours. The quadratic dependence of the second-harmonic Josephson energy on $v_A$ modifies the shape of the baryon-number current rather than simply increasing its magnitude.

Figure~\ref{fig:IbarB_I_theta_rA_rh01} shows the corresponding CP-conjugate baryon-number current $\bar{I}_{B}^{CP}$ for $h_{J}=0.1$. Its overall magnitude and dependence on the condensate amplitude are similar to Fig.~\ref{fig:IB_theta_rA_rh01}, but the positive and negative lobes appear at different values of $\Theta$. The comparison of the two figures shows that regions of large positive $I_B$ generally correspond to negative $\bar{I}_{B}^{CP}$, due to the CP-conjugate phase transformation and the opposite baryon-number transfer assignments.
Beyond the overall sign reversal, the CP-sensitive differences appear in the positions of the zeros and extrema and in the current magnitudes, reflecting the distinct second-harmonic phase structures.

Figure~\ref{fig:IbarB_I_theta_rA_rh05} shows the CP-conjugate baryon-number current $\bar{I}_{B}^{CP}$ for $h_{J}=0.5$. The second harmonic gives rise to a stronger modulation of the CP-conjugate current, introduces additional regions of alternating sign, and shifts the dominant positive and negative regions relative to Figure~\ref{fig:IB_theta_rA_rh05}.
Comparison of Figures~\ref{fig:IB_theta_rA_rh05} and \ref{fig:IbarB_I_theta_rA_rh05} shows that a sizable second harmonic enhances the differences between the ordinary and CP-conjugate baryon-number currents.

Figures~\ref{fig:IB_theta_rA_rh01}-\ref{fig:IbarB_I_theta_rA_rh05} show how the condensate amplitude and second-harmonic strength affect the ordinary and CP-conjugate baryon-number currents. Since $E_{J,2}$ grows faster with $v_A$ than $E_{J,1}$, increasing condensate amplitude enhances the baryon-number Josephson current and increases the relative contribution of the second harmonic. Comparison of $I_B$ and $\bar I_B$ reveals phase-dependent differences between the ordinary and CP-conjugate currents, which become more pronounced as the second-harmonic strength increases. These results connect multi-harmonic coherent conversion with baryon-number transfer and CP-sensitive interference at the macroscopic level.

\section{Conclusion}
\label{sec:conclusion}

We develop a basis-invariant phenomenological description of multi-harmonic Josephson dynamics in multicomponent condensates with non-Abelian internal symmetries. The basic building blocks are symmetry-invariant conversion channels, characterized by integer phase-winding numbers. In the general formalism, the winding number $q_a$ determines the Josephson harmonic but does not necessarily correspond to a microscopic charge transfer. In the neutron--antineutron application, the winding number is additionally used to count elementary pair-conversion units, so that the two harmonics represent single- and double-conversion contributions. The second channel need not be the square of the first, since distinct symmetry-allowed invariant contractions may have the same field content and winding number but different tensor structures.

The reduced two-level Hamiltonian should be interpreted as a collective description of the low-energy states. The basis states represent dressed collective condensate configurations dominated by neutron $^1S_0$ and antineutron $^3P_2$ pairing, rather than exact two-particle states with definite baryon number. Projection of the invariant channels onto the collective subspace yields the off-diagonal mixing amplitude $M_{\rm eff}=M_1+M_2$. The matching coefficients $\kappa_1$ and $\kappa_2$ account for collective-state overlaps and microscopic effects associated with the projection. The two projected channels can therefore interfere in the branch-mixing amplitude despite carrying different microscopic baryon-number transfers. The resulting $P(t)$ describes the transition probability between collective branches, while $t_{\rm osc}$ characterizes the coherent mixing timescale. Neither quantity alone determines the amount of baryon number transferred.

The second harmonic can significantly modify the current-phase relation and the CP-sensitive conversion observables. The ordinary and CP-conjugate channels are related by the transformation in Eq.~\eqref{eq:CP-channel-transform}. Throughout the numerical analysis, we adopt the fixed phase-alignment prescription $\zeta_I=-2\gamma_1$ to align the first harmonic. We separate the relative CP-odd phase $\Delta_{\rm odd}=2\delta_1-\delta_2$ from the CP-even channel phase $\Delta_{\rm even}=2\gamma_1-\gamma_2$, while keeping the physical condensate phase $\Theta$. For the phase configurations considered here, the CP-sensitive asymmetries in the current magnitude and transition probability vanish in the single-harmonic limit and become nonzero through interference between the first- and second-harmonic channels. Over the parameter range studied, increasing the relative strength of the second harmonic enhances the differences in mixing strength and Josephson current between the ordinary and CP-conjugate processes.

The baryon-number current incorporates the channel-dependent baryon-number transfer explicitly. The first-harmonic contributions cancel exactly in $I_B+\bar I_B$ under the adopted phase-alignment prescription, leaving only the second-harmonic contribution to the residual current. This residual current measures the incomplete cancellation between the ordinary and CP-conjugate baryon-number currents. Interpreting the residual current as a net baryon-number production rate requires specifying the populations and relative normalization of the ordinary and CP-conjugate initial sectors.

The present model provides an effective phenomenological description of coherent conversion but does not constitute a first-principles quantitative prediction for neutron-star matter. A microscopic calculation is needed to determine the conversion couplings ($g_{1}$ and $g_{2}$), projection coefficients ($\kappa_{1}$ and $\kappa_{2}$), explicit invariant operators, auxiliary structure ($X$), coherent and overlap volumes, and medium-dependent response functions. The residual-detuning matching parameter and benchmark oscillation scales are also phenomenological inputs rather than predictions derived from microscopic dynamics. In realistic neutron-star matter, both the condensate structure and the effective coherent response \cite{haskell2019superfluidity} may be modified by finite temperature and density, spatially inhomogeneous pairing, and collective superfluid dynamics. Neutron-antineutron conversion in matter is also strongly affected by differences in their optical potentials and by antineutron absorption and annihilation. A realistic treatment must therefore include medium-induced level shifts and absorptive effects beyond the Hermitian two-state Hamiltonian used here \cite{phillips2016neutron}. Thus an important direction of future work is to determine these effective parameters from a microscopic dense-matter calculation.

Subject to these limitations, the invariant-channel formalism describes collective-state mixing, CP-sensitive interference, and charge transfer generated by multi-harmonic channels with non-Abelian structure. In particular, such a microscopic treatment needs to determine the baryon-number content of the collective branches and the projected double-conversion matrix element. Projection onto states with approximately definite baryon number could strongly suppress $\kappa_2$, potentially reducing it to zero.

The construction also admits extensions to other paired sectors. More generally, both collective sectors may correspond to other paired degrees of freedom, as long as the participating fields allow symmetry-invariant conversion operators and admit a coherent low-energy description. One possible extension is a conversion between a neutron Cooper-pair sector and a paired sterile-fermion sector, $nn\rightarrow \bar{\nu}_{s}\bar{\nu}_{s}$, where the sterile-antineutrino pair is treated as an effective bosonic order parameter rather than as a single fermionic field.\footnote{Neutrino superconductivity has been discussed in previous studies (see, for example, Ref.~\cite{kapusta2004neutrino}).}

The same invariant-channel construction can then be used to define the phase windings, Josephson harmonics, and the corresponding reduced two-level dynamics. The charge assignments, however, need to be changed to reflect the baryon- and lepton-number content of the two sectors. For a Dirac sterile-antineutrino pair, for example, $B=0$ and $L=-2$. The elementary process $nn\rightarrow\bar{\nu}_{s}\bar{\nu}_{s}$ therefore gives $\Delta B=-2$ and $\Delta L=-2$ and consequently preserves $B-L$. A quantitative treatment of such a scenario would require a microscopic mechanism for both the conversion interaction and the formation of a coherent sterile-fermion paired state. Other possible applications include dark-sector fermion condensates, hidden-sector superfluids, particle-antiparticle paired phases, and related multicomponent systems with several symmetry-allowed conversion channels. These examples indicate that the formalism is not specific to neutron--antineutron pairing, but can be applied more broadly to coherent conversion between other coupled collective sectors.

\section*{Acknowledgments}

This work is supported by the National Natural Science Foundation of China (Grant No. 12104187), and Macao Young Scholars Program (No. AM2021001).

\clearpage

\bibliography{reference}
\end{document}